\documentclass[aps,twocolumn,superscriptaddress,longbibliography,notitlepage]{revtex4-2}

\usepackage{graphicx}
\usepackage{bm}
\usepackage{braket}
\usepackage{amsmath,amssymb,amsthm,mathrsfs,amsfonts,dsfont,mathtools}
\usepackage[ruled,vlined,linesnumbered]{algorithm2e}

\theoremstyle{plain}
\newtheorem{definition}{Definition}
\newtheorem{theorem}{Theorem}
\newtheorem{lemma}{Lemma}
\newtheorem{proposition}{Proposition}

\usepackage{color,xcolor}
\usepackage{adjustbox}
\usepackage{tabularx}
\usepackage{array}
\usepackage{multirow}
\usepackage[colorlinks=true,linkcolor=blue,citecolor=blue,urlcolor=blue,pdfauthor={ },pdftitle={ },pdfsubject={ },pdfkeywords={ }]{hyperref}
\usepackage{newtxtext,newtxmath}
\usepackage{makecell}
\usepackage{url}
\usepackage{booktabs}
\usepackage{nicefrac} 
\usepackage{makeidx}
\usepackage{leftindex}
\usepackage[caption=false]{subfig}
\usepackage{float}

\begin{document}

\title{Krylov-based Quantum Sampling for Combinatorial Optimization}

\author{Changjae Im}
 \email{imcj99@yonsei.ac.kr}
 \affiliation{Department of Statistics and Data Science, Yonsei University} 
\author{Daniel K. Park}
 \email{dkd.park@yonsei.ac.kr}
 \affiliation{Department of Statistics and Data Science, Yonsei University}
 \affiliation{Department of Applied Statistics, Yonsei University}
 \affiliation{Department of Quantum Information, Yonsei University}

\begin{abstract}
Combinatorial optimization underpins a wide range of scientific and industrial applications, yet finding high-quality solutions remains computationally challenging. Quantum computing has been explored to address these problems, but variational approaches such as the quantum approximate optimization algorithm (QAOA) face costly parameter optimization and trainability challenges. Quantum Krylov subspace methods offer a non-variational approach with rigorous convergence bounds under suitable conditions, but their direct use for combinatorial optimization is ineffective, as evolution under a diagonal cost Hamiltonian leaves computational-basis measurement probabilities unchanged. Here, we introduce Iterative Krylov-based Quantum Sampling (IKQS). By generating Krylov states with a problem-informed non-diagonal Hamiltonian and iteratively updating the reference state, IKQS biases sampling toward high-quality solutions without iterative variational parameter optimization. We derive a conditional theoretical guarantee on the probability of sampling near-optimal solutions. We further combine classically optimized instantaneous quantum polynomial-time circuits with Krylov dynamics, improving solution quality under fixed sampling budgets. Experiments on weighted MaxCut, MIS, and Max-$2$-SAT problems using IBM quantum processors with up to 154 qubits demonstrate competitive optimization performance, with IKQS outperforming the evaluated QAOA baselines in most tested settings.
\end{abstract}

\maketitle

\section{Introduction}

Combinatorial optimization problems (COPs) arise in a wide range of scientific, engineering, and industrial applications, including scheduling, resource allocation, network design, and graph optimization~\cite{10.3389/fphy.2014.00005,glover2019tutorialformulatingusingqubo,venturelli2016quantumannealingimplementationjobshop,Shmoys1993,Jain2001,Goemans1995gw}.
Many important COPs are NP-hard, with exponentially large search spaces that render exhaustive search impractical for large instances~\cite{Karp1972}.
This computational challenge has motivated substantial interest in quantum algorithms for combinatorial optimization~\cite{PhysRevE.58.5355,Cerezo2021vqa,farhi2014qaoa, RevModPhys.94.015004}.
In its adiabatic formulation, quantum annealing (QA) seeks low-energy solutions by gradually evolving a quantum system toward the ground state of a problem Hamiltonian. However, small spectral gaps can require long evolution times~\cite{RevModPhys.90.015002}.
Moreover, achieving fault-tolerant computation directly in analog quantum annealing remains an open challenge~\cite{PhysRevX.3.041013}, whereas gate-based quantum computing provides a well-established theoretical framework for fault tolerance~\cite{aharonov1997fault,Campbell2017FTQC}.
Among gate-based approaches to combinatorial optimization, variational quantum algorithms (VQAs), such as the quantum approximate optimization algorithm (QAOA), have been extensively studied~\cite{Cerezo2021vqa,farhi2014qaoa}.
However, their reliance on iterative parameter optimization can incur substantial computational overhead and pose trainability challenges as the problem size increases~\cite{McClean2018barren,Cerezo2021barren, PhysRevLett.127.120502,Arrasmith2021effectofbarren}.
These limitations motivate the exploration of non-variational gate-based approaches to quantum optimization.

Quantum Krylov subspace methods (QKSMs) provide a non-variational framework for extracting low-energy information from quantum systems~\cite{parrish2019qfd, Cortes2022qksa, Yoshioka2025kqd, yu2025skqd}.
Rather than optimizing a parameterized circuit, these methods generate a sequence of quantum states through Hamiltonian time evolution from a reference state and use the resulting subspace to approximate low-energy properties of the target Hamiltonian.
An important theoretical advantage of QKSMs is that their approximation errors and convergence behavior can be rigorously characterized under suitable conditions on the spectral properties of the Hamiltonian and the reference state.
The required subspace information is obtained from quantum-state preparation and measurement, while a reduced eigenvalue problem is solved classically.
Recent developments in Krylov quantum diagonalization (KQD) have demonstrated the potential of this approach on quantum hardware~\cite{Yoshioka2025kqd}.
Sample-based Krylov quantum diagonalization (SKQD) extends this approach by using computational-basis samples of the Krylov states to construct a reduced subspace for classical post-processing~\cite{yu2025skqd}.
This perspective is particularly relevant to combinatorial optimization, where useful information is ultimately encoded in classical configurations rather than in the full quantum state.

However, directly applying conventional Krylov methods to combinatorial optimization is not straightforward. 
In a typical formulation, the objective function is represented by a cost Hamiltonian that is diagonal in the computational basis.
Consequently, diagonalization within a subspace of sampled computational-basis states provides little additional benefit beyond evaluating the objective values of the sampled configurations themselves.
More importantly, time evolution under a diagonal cost Hamiltonian changes only the phases of the computational-basis amplitudes and therefore leaves the measurement probabilities unchanged.
As a result, Krylov evolution generated solely by the cost Hamiltonian cannot guide the sampling distribution toward high-quality solutions.
This observation motivates the use of non-diagonal dynamics that can redistribute probability across the solution space while preserving problem-specific information.

In this work, we develop a Krylov-based quantum sampling framework for combinatorial optimization based on a problem-informed non-diagonal Hamiltonian.
The proposed construction combines the objective information encoded by the cost Hamiltonian with a transverse-field mixing term that makes the Hamiltonian non-diagonal and couples neighboring configurations in Hamming space.
This design allows the Krylov quantum dynamics to
redistribute probability across computational-basis states while retaining information about the objective landscape.
In contrast to conventional Krylov approaches that primarily aim to reconstruct a low-energy eigenstate or estimate its energy, our approach treats the computational-basis configurations generated during Krylov evolution as the candidate solutions.
The goal is therefore not to reconstruct the ground state itself, but to exploit the structure of the Krylov dynamics to generate high-quality candidate solutions.
The theoretical analysis developed in this work further provides a connection between the low-energy structure of the sampling Hamiltonian and the probability of observing high-quality configurations.

A remaining challenge is that the effectiveness of a Krylov subspace generally depends on the choice of the reference state, while a suitable reference state is rarely known in advance for a COP. 
In particular, an uninformed initial reference state may have limited overlap with the relevant low-energy subspace, restricting the effectiveness of Krylov-based sampling. 
To address this challenge, we propose \textit{Iterative Krylov-based Quantum Sampling} (IKQS), which combines Krylov dynamics with iterative reference-state updates. 
Starting from an easily preparable initial state, IKQS repeatedly generates Krylov states, samples candidate configurations, evaluates their objective values, and updates the reference state using high-quality solutions discovered in the previous iteration. 
These two components play complementary roles: Krylov dynamics enables exploration of the solution space through problem-informed quantum evolution, while iterative selection exploits the discovered high-quality configurations to construct potentially more favorable reference states for subsequent sampling. 
Through this feedback process, IKQS adaptively redirects sampling toward promising regions of the solution space without requiring an optimization loop over continuous circuit parameters. 
The framework can also incorporate multiple reference states to maintain broader exploration and can be combined naturally with classical local search or feasibility-recovery procedures.
As an additional contribution, we integrate classically optimized instantaneous quantum polynomial-time (IQP) circuits into the IKQS framework to construct problem-informed initial reference states. 
Rather than starting from an uninformed uniform superposition, this approach leverages the solution structure captured by IQP optimization to provide a more favorable starting point for Krylov-based sampling. 
The resulting framework combines classically optimized state preparation with quantum Krylov dynamics and iterative reference-state updates, enabling the exploration and refinement of promising regions of the solution space without requiring variational parameter optimization on quantum hardware.

We evaluate IKQS on weighted maximum cut (MaxCut), weighted maximum independent set (MIS), and weighted maximum 2-satisfiability (Max-$2$-SAT) problems using numerical simulations and IBM quantum hardware, with problem instances of $16$, $32$, $64$, $118$ and $154$ qubits.
Comparisons with classical and quantum baselines under fixed sampling budgets demonstrate the ability of IKQS to generate high-quality candidate solutions across different problem sizes.
In particular, incorporating a classically optimized IQP state as the initial reference state improves sampling performance over uniform initialization in several tested settings, highlighting the benefit of combining problem-informed state preparation with Krylov-based sampling.
Classical post-processing, including local refinement for MaxCut and Max-$2$-SAT and feasibility recovery for MIS, further improves solution quality under hardware noise.
These results demonstrate the potential of Krylov-based quantum sampling as a non-variational framework for near-term quantum combinatorial optimization.

\section{Background}
\label{sec:background}

\subsection{Combinatorial Optimization}
\label{sec:background_cop}

A combinatorial optimization problem (COP) seeks an optimal configuration over a discrete feasible set.
We focus on binary graph optimization problems, where candidate configurations are represented by bitstrings.
Many such problems, including those considered in our
experiments, can be formulated as quadratic unconstrained binary optimization (QUBO) problems of the form
\begin{equation}
    \min_{\mathbf{x}\in\{0,1\}^{n}}
    C(\mathbf{x})
    =
    \mathbf{x}^{\top} Q \mathbf{x},
    \label{eq:qubo}
\end{equation}
where $\mathbf{x}=(x_1,\ldots,x_n)^{\top}$ is a binary vector and $Q\in\mathbb{R}^{n\times n}$ specifies the interactions among the binary variables.
Linear terms can be included in the diagonal entries of $Q$ since $x_i^2=x_i$ for $x_i\in\{0,1\}$.
Constrained binary optimization problems can also be converted into QUBO form by incorporating the constraints into the objective through penalty terms.

A QUBO objective can be encoded into a quantum cost Hamiltonian by mapping each binary variable $x_i\in\{0,1\}$ to a spin variable $z_i\in\{-1,+1\}$ according to $z_i=1-2x_i$.
Identifying $z_i$ with the eigenvalue of the Pauli-$Z$ operator on qubit $i$ leads to the standard operator mapping
\begin{equation}
    x_i
    \longmapsto
    \frac{I-Z_i}{2},
    \label{eq:binary_to_pauli}
\end{equation}
where $Z_i$ denotes the Pauli-$Z$ operator acting on qubit $i$.
The resulting cost Hamiltonian $H_C$ is diagonal in the computational basis, and each bitstring $\mathbf{x}\in\{0,1\}^n$ is associated with the computational-basis state $\ket{\mathbf{x}}$.
After discarding terms proportional to the identity, which do not affect the optimal configuration, the minimizers satisfy
\begin{equation}
    \arg\min_{\mathbf{x}\in\{0,1\}^n} C(\mathbf{x})
    =
    \arg\min_{\mathbf{x}\in\{0,1\}^n}
    \bra{\mathbf{x}} H_C \ket{\mathbf{x}}.
    \label{eq:cost_hamiltonian_mapping}
\end{equation}
Consequently, minimizing the QUBO objective is equivalent to finding a computational-basis ground state of $H_C$, whose bitstring represents an optimal solution.
Hereafter, we use $C(\mathbf{x})$ to denote the classical cost associated with $H_C$, satisfying $H_C\ket{\mathbf{x}}=C(\mathbf{x})\ket{\mathbf{x}}$.
Additive shifts and positive rescalings of the cost function do not affect its minimizers.

In this work, we demonstrate the proof-of-principle through three representative combinatorial optimization problems: weighted maximum cut (MaxCut), weighted maximum independent set (MIS), and weighted maximum 2-satisfiability (Max-$2$-SAT).

\subsubsection{Weighted MaxCut}
\label{sec:background_maxcut}

Let $G=(V,E,w)$ be an undirected weighted graph, where
$V=\{1,\ldots,n\}$ is the set of vertices, $E$ is the set of edges, and $w_{ij}>0$ denotes the weight of edge $(i,j)\in E$.
The weighted MaxCut problem partitions the vertices into two disjoint sets to maximize the total weight of the edges crossing the partition.
Using a binary variable $x_i\in\{0,1\}$ to denote the partition assignment of vertex $i$, the problem is written as
\begin{equation}
    \max_{\mathbf{x}\in\{0,1\}^{n}}
    \sum_{(i,j)\in E}
    w_{ij}
    \left(
        x_i+x_j-2x_i x_j
    \right).
    \label{eq:maxcut_binary}
\end{equation}
Applying the mapping in Eq.~\eqref{eq:binary_to_pauli}, maximizing the weighted cut value is equivalent, up to an additive constant and a positive scaling factor, to minimizing the cost Hamiltonian
\begin{equation}
    H_{\mathrm{MaxCut}}
    =
    \sum_{(i,j)\in E}
    w_{ij} Z_i Z_j .
    \label{eq:maxcut_hamiltonian}
\end{equation}
Each computational-basis state $\ket{\mathbf{x}}$ corresponds to a feasible cut, and its energy under $H_{\mathrm{MaxCut}}$ encodes the quality of the corresponding solution.

\subsubsection{Weighted MIS}
\label{sec:background_mis}

An independent set $S\subseteq V$ is a subset of vertices such that no two vertices in $S$ are connected by an edge.
Given a vertex weight $w_i>0$ for each $i\in V$, the weighted MIS problem seeks an independent set with maximum total vertex weight,
\begin{equation}
    \max_{S\subseteq V}
    \sum_{i\in S} w_i
    \qquad
    \text{s.t.}\quad
    \{i,j\}\nsubseteq S,
    \quad
    \forall (i,j)\in E .
    \label{eq:mis_set}
\end{equation}
Introducing binary variables $x_i\in\{0,1\}$, where $x_i=1$ indicates that vertex $i$ is selected, the problem can equivalently be expressed as
\begin{equation}
    \max_{\mathbf{x}\in\{0,1\}^{n}}
    \sum_{i\in V} w_i x_i
    \qquad
    \text{s.t.}\quad
    x_i x_j = 0,
    \quad
    \forall (i,j)\in E .
    \label{eq:mis_constrained}
\end{equation}
To express the constrained problem in QUBO form, violations of the independence constraints are penalized in the objective:
\begin{equation}
    \max_{\mathbf{x}\in\{0,1\}^{n}}
    \left[
        \sum_{i\in V} w_i x_i
        -
        \lambda
        \sum_{(i,j)\in E} x_i x_j
    \right],
    \qquad
    \lambda > \max_i w_i ,
    \label{eq:mis_qubo}
\end{equation}
where $\lambda>0$ is the penalty coefficient. 
The quadratic penalty increases whenever two adjacent vertices are simultaneously selected and thus discourages infeasible configurations.

Using the mapping in Eq.~\eqref{eq:binary_to_pauli} and discarding additive constants, the corresponding cost Hamiltonian is
\begin{equation}
    H_{\mathrm{MIS}}
    =
    \sum_{i\in V}
    \left(
        \frac{w_i}{2}
        -
        \frac{\lambda d_i}{4}
    \right) Z_i
    +
    \frac{\lambda}{4}
    \sum_{(i,j)\in E}
    Z_i Z_j ,
    \label{eq:mis_hamiltonian}
\end{equation}
where $d_i$ denotes the degree of vertex $i$. 
Unlike MaxCut, for which every bitstring represents a feasible solution, a bitstring for MIS may violate the independence constraints by selecting adjacent vertices simultaneously.

\subsubsection{Weighted Max-$k$-SAT}
\label{sec:background_maxksat}

Let $x_1,\ldots,x_n$ be Boolean variables with $x_i\in\{0,1\}$, and let $\mathcal{C}$ be a set of weighted clauses, each consisting of a disjunction of at most $k$ literals.
A literal is either a Boolean variable $x_i$ or its negation $\neg x_i$.
Let $w_c>0$ denote the weight of clause $c\in\mathcal{C}$, and let $V_c\subseteq\{1,\ldots,n\}$ denote the set of variable indices in clause $c$, with $|V_c|\leq k$.
The weighted Max-$k$-SAT problem seeks a truth assignment that maximizes the total weight of satisfied clauses.
While the satisfiability of a $2$-SAT formula can be determined in polynomial time, Max-$k$-SAT is NP-hard for $k\geq 2$.
However, if a Max-$2$-SAT instance is satisfiable, the optimization problem reduces to a 2-SAT problem, which can be solved in polynomial time.

For each clause $c\in\mathcal{C}$, we introduce sign parameters $a_{ci}\in\{-1,+1\}$ for $i\in V_c$, where $a_{ci}=+1$ denotes a positive literal and $a_{ci}=-1$ denotes a negated literal.
The weighted Max-$k$-SAT problem can be formulated as
\begin{equation}
    \max_{\mathbf{x}\in\{0,1\}^{n}}
    \sum_{c\in\mathcal{C}} w_c
    \left[
        1-
        \prod_{i\in V_c}
        \frac{1+a_{ci}(1-2x_i)}{2}
    \right].
    \label{eq:maxksat_binary}
\end{equation}

Applying the mapping in Eq.~\eqref{eq:binary_to_pauli} and discarding additive constants, the corresponding cost Hamiltonian is given by
\begin{equation}
    H_{\mathrm{SAT}}
    =
    \sum_{c\in\mathcal{C}}
    \frac{w_c}{2^{|V_c|}}
    \left[
        \prod_{i\in V_c}(I+a_{ci}Z_i)-I
    \right].
    \label{eq:maxksat_hamiltonian}
\end{equation}
The resulting Hamiltonian contains at most $k$-body Pauli-$Z$ interactions, and its ground states correspond to truth assignments that maximize the total weight of satisfied clauses.

In particular, for $k=2$, the weighted Max-$2$-SAT problem
can be formulated as a QUBO problem, and the corresponding
cost Hamiltonian reduces to
\begin{equation}
    H_{\mathrm{SAT}}
    =
    \sum_{c\in\mathcal{C}}
    \frac{w_c}{2^{|V_c|}}
    \left(
        \sum_{i\in V_c} a_{ci}Z_i
        +
        \sum_{\substack{i,j\in V_c\\i<j}}
        a_{ci}a_{cj}Z_iZ_j
    \right).
    \label{eq:max2sat_hamiltonian}
\end{equation}

\subsection{Quantum Krylov Subspace Methods}
\label{sec:background_qksm}

Estimating the ground-state energy and approximating the corresponding ground state of a Hamiltonian are central tasks in quantum simulation.
Several quantum approaches have been developed for this purpose. 
Quantum phase estimation (QPE) estimates eigenvalues through controlled time evolution, but generally requires deep quantum circuits and the preparation of an initial state with sufficiently large overlap with the target eigenstate~\cite{kitaev1995qpe, PhysRevLett.83.5162}.
Variational quantum algorithms, such as the variational quantum eigensolver (VQE), instead optimize a parameterized quantum state by minimizing its energy expectation value~\cite{Peruzzo2014vqe}.
While suitable for shallower circuits, variational methods require repeated quantum measurements and classical parameter optimization, whose cost can become substantial as the system size and the number of variational parameters increase~\cite{Tilly_2022vqe}.

An alternative is to restrict the eigenvalue problem to a reduced subspace that captures the relevant low-energy spectral information, rather than working in the full Hilbert space.
Quantum Krylov subspace methods (QKSMs) systematically construct such a subspace from time-evolved reference states generated by repeated applications of the Hamiltonian evolution operator~\cite{parrish2019qfd, Cortes2022qksa, Yoshioka2025kqd, yu2025skqd}.
Given a Hamiltonian $H$, a reference state $\ket{\psi_0}$, and a time step $\Delta t$, we define
\begin{equation}
    U = e^{-iH\Delta t},
\end{equation}
and construct the unitary Krylov subspace spanned by $D$ Krylov states
\begin{equation}
    \mathcal{K}_D(H,\ket{\psi_0})
    =
    \operatorname{span}
    \left\{
        \ket{\psi_d}
    \right\}_{d=0}^{D-1},
    \quad
    \ket{\psi_d}
    =
    U^d\ket{\psi_0}.
    \label{eq:unitary_krylov}
\end{equation}
QKSMs use quantum hardware to prepare these Krylov states and extract information required to solve a reduced eigenvalue problem classically.

\subsubsection{Krylov Quantum Diagonalization}
\label{sec:background_kqd}

Krylov Quantum Diagonalization (KQD) applies the Rayleigh--Ritz procedure to the Krylov subspace $\mathcal{K}_D(H,\ket{\psi_0})$ to approximate low-energy eigenvalues and eigenstates of the Hamiltonian $H$~\cite{Yoshioka2025kqd}.
Since the Krylov states $\{\ket{\psi_d}\}_{d=0}^{D-1}$ are generally nonorthogonal, the Rayleigh--Ritz procedure involves the projected Hamiltonian matrix $\tilde{H}\in\mathbb{C}^{D\times D}$ and the overlap matrix $\tilde{S}\in\mathbb{C}^{D\times D}$, defined by
\begin{align}
    \tilde{H}_{kl}
    &=
    \bra{\psi_k}H\ket{\psi_l},
    \qquad
    \tilde{S}_{kl}
    =
    \braket{\psi_k|\psi_l},
    \label{eq:kqd_hamiltonian_overlap}
\end{align}
for $k,l=0,\ldots,D-1$.
The Ritz values and the corresponding expansion coefficients are obtained by solving the generalized eigenvalue problem
\begin{equation}
    \tilde{H}\mathbf{v}^{(\alpha)}
    =
    \tilde{E}_{\alpha}
    \tilde{S}\mathbf{v}^{(\alpha)},
    \label{eq:kqd_gevp}
\end{equation}
where $\tilde{E}_{\alpha}$ is the $\alpha$th Ritz value and $\mathbf{v}^{(\alpha)}$ contains the expansion coefficients of the corresponding Ritz state,
\begin{equation}
    \ket{\tilde{\phi}_{\alpha}}
    =
    \sum_{d=0}^{D-1}
    v_d^{(\alpha)}
    \ket{\psi_d}.
    \label{eq:kqd_ritz}
\end{equation}
In particular, the lowest Ritz value $\tilde{E}_0$ approximates the ground-state energy of $H$, while the corresponding Ritz state $\ket{\tilde{\phi}_0}$ approximates its ground state.

\subsubsection{Sample-based Krylov Quantum Diagonalization}
\label{sec:background_skqd}

A practical challenge of KQD is that the matrix elements of the projected Hamiltonian $\tilde{H}$ and overlap matrix $\tilde{S}$ must be estimated from quantum measurements, which can incur substantial sampling overhead and become sensitive to statistical and hardware noise.
To avoid the direct estimation of these projected matrices, Sample-based Krylov Quantum Diagonalization (SKQD) modifies the conventional KQD procedure by constructing a reduced subspace from computational-basis configurations sampled from the Krylov states~\cite{yu2025skqd}. 
Let
\begin{equation}
    \mathcal{B}
    =
    \left\{
        \ket{b_m}
    \right\}_{m=0}^{M-1}
\end{equation}
denote the set of sampled computational-basis states retained for the reduced subspace, where $M$ is the number of distinct sampled configurations.
The Hamiltonian is projected onto this sampled basis as
\begin{equation}
    \tilde{H}_{kl}
    =
    \bra{b_k}{H}\ket{b_l},
    \qquad
    k,l=0,\ldots,M-1.
    \label{eq:skqd_hamiltonian}
\end{equation}
Because computational-basis states form an orthonormal basis, the generalized eigenvalue problem reduces to the standard eigenvalue problem
\begin{equation}
    \tilde{H}\mathbf{v}^{(\alpha)}
    =
    \tilde{E}_{\alpha}\mathbf{v}^{(\alpha)},
    \label{eq:skqd_evp}
\end{equation}
with the approximate eigenstate corresponding to the $\alpha$th Ritz value $\tilde{E}_{\alpha}$ given by
\begin{equation}
    \ket{\tilde{\phi}_{\alpha}}
    =
    \sum_{m=0}^{M-1}
    v_m^{(\alpha)}
    \ket{b_m}.
    \label{eq:skqd_ritz}
\end{equation}

\section{Quantum Krylov Subspace Method for Combinatorial Optimization}
\label{sec:qksm_cop}

As discussed in Sec.~\ref{sec:background_cop}, COPs can be formulated as finding a computational-basis ground state of the corresponding cost Hamiltonian $H_C$.
Since QKSMs are designed to approximate low-energy properties of a target Hamiltonian, it is natural to consider their application to COPs.
However, several issues arise when conventional QKSMs are applied directly to this setting, as discussed below.

\subsection{Krylov-based Quantum Sampling}
\label{sec:kqs}

In conventional QKSMs, a low-energy eigenstate of the target Hamiltonian is approximated by a Ritz state constructed as a linear combination of the Krylov states or sampled basis states, as shown in Eqs.~\eqref{eq:kqd_ritz} and~\eqref{eq:skqd_ritz}, respectively.
For COPs, however, the desired output is ultimately a classical configuration rather than the Ritz state itself.
We therefore shift our focus from reconstructing the Ritz state to the computational-basis configurations sampled from the Krylov states.
Although we do not explicitly reconstruct the Ritz state, the existence of a good low-energy approximation within the Krylov subspace implies that high-quality configurations have non-negligible aggregate visibility across the Krylov states.

Under this perspective, the diagonalization step reduces to selecting the lowest-cost configuration among the sampled basis states.
Since the cost Hamiltonian $H_C$ is diagonal in the computational basis, the projected Hamiltonian defined in Eq.~\eqref{eq:skqd_hamiltonian} is also diagonal:
\begin{equation}
    \tilde{H}_{kl}
    =
    \braket{b_k|H_C|b_l}
    =
    C(b_k)\delta_{kl}.
    \label{eq:sampled_cost_hamiltonian}
\end{equation}
Hence, its lowest eigenvalue corresponds simply to the minimum objective value among the sampled configurations,
\begin{equation}
    b_{\mathrm{best}}
    =
    \arg\min_{b\in\mathcal{B}} C(b).
    \label{eq:best_sample}
\end{equation}
Rather than solving an additional eigenvalue problem, we therefore directly evaluate the sampled configurations and retain those with low objective values.

A more fundamental issue arises when the cost Hamiltonian itself is used to generate the Krylov states.
For an arbitrary reference state
$
    |\psi_0\rangle
    =
    \sum_{\boldsymbol{z}}
    \alpha_{\boldsymbol{z}}
    |\boldsymbol{z}\rangle,
$
the time evolution under the diagonal cost Hamiltonian is
\begin{equation}
    e^{-itH_C}|\psi_0\rangle
    =
    \sum_{\boldsymbol{z}}
    \alpha_{\boldsymbol{z}}
    e^{-itC(\boldsymbol{z})}
    |\boldsymbol{z}\rangle.
\end{equation}
Therefore,
\begin{equation}
    \left|
        \langle\boldsymbol{z}|
        e^{-itH_C}
        |\psi_0\rangle
    \right|^2
    =
    |\alpha_{\boldsymbol{z}}|^2,
\end{equation}
and the computational-basis measurement probabilities remain unchanged throughout the Krylov evolution.
Thus, evolution under $H_C$ changes only the phases of the computational-basis amplitudes and cannot alter the sampling distribution.

\subsubsection{Sampling Hamiltonian}
To induce a nontrivial sampling distribution while retaining the problem structure encoded in $H_C$, we introduce a sampling Hamiltonian by augmenting the cost Hamiltonian with a weighted transverse-field mixing term
\begin{equation}
    H_\gamma
    =
    H_C-\gamma H_X,
    \qquad
    H_X
    =
    \sum_{i=1}^{n}\kappa_i X_i,
    \label{eq:sampling_hamiltonian}
\end{equation}
where $\gamma>0$, $\kappa_i\geq0$, and not all $\kappa_i$ are zero.
The coefficient $\kappa_i$ determines the transverse-field strength associated with the $i$th variable and can be chosen to incorporate problem-specific information.
For a fixed choice of $\{\kappa_i\}$, $\gamma$ controls the overall strength of the transverse-field term relative to the cost Hamiltonian.
Since $X_i$ flips the $i$th bit, $H_X$ couples computational-basis configurations at Hamming distance one, allowing probability to be redistributed among neighboring configurations.

The ground-state amplitudes induced by this weighted transverse-field Hamiltonian are characterized by the following proposition.

\begin{proposition}
\label{prop:ground_state_amplitude}
Consider
\begin{equation}
    H_\gamma
    =
    H_C-\gamma H_X,
\end{equation}
where
\begin{equation}
    H_C\ket{z}
    =
    C_z\ket{z},
    \qquad
    H_X
    =
    \sum_{i=1}^{n}\kappa_i X_i,
\end{equation}
with $\gamma>0$, $\kappa_i\in\mathbb{R}$, and at least one $\kappa_i\neq 0$.
Suppose that
\begin{equation}
    \ket{\phi_0}
    =
    \sum_{z\in\{0,1\}^n}
    a_z\ket{z}
\end{equation}
is a ground state of $H_\gamma$ with ground-state energy $E_0$.
Then, for every $z\in\{0,1\}^n$,
\begin{equation}
    a_z
    =
    \frac{\gamma}{C_z-E_0}
    \sum_{i=1}^{n}
    \kappa_i a_{z\oplus e_i},
    \label{eq:main_ground_state_amplitude}
\end{equation}
where $z\oplus e_i$ denotes the bitstring obtained by flipping the $i$th bit of $z$.
\end{proposition}

For the sampling Hamiltonian in Eq.~\eqref{eq:sampling_hamiltonian}, the coefficients $\kappa_i$ are chosen to be non-negative.
By the Perron--Frobenius theorem, the resulting non-positive off-diagonal structure guarantees the existence of a ground state with non-negative computational-basis amplitudes.
Hence, the neighboring terms $\kappa_i a_{z\oplus e_i}$ in Eq.~\eqref{eq:main_ground_state_amplitude} contribute constructively without cancellation.

Proposition~\ref{prop:ground_state_amplitude} therefore shows that the ground-state amplitude of a configuration is determined jointly by its own cost and the amplitudes of neighboring configurations.
For a fixed positive contribution from neighboring configurations, a smaller energy difference $C_z-E_0>0$ leads to a larger amplitude $a_z$.
At the same time, for a fixed energy difference, a larger weighted contribution from neighboring configurations leads to a larger amplitude.
Thus, the ground-state distribution of $H_\gamma$ reflects both the objective value of each configuration and the local structure of its surrounding configurations. 
The proof of Proposition~\ref{prop:ground_state_amplitude} is provided in Sec.~\ref{supp1} of the Supplementary Information.

\begin{figure}[t]
    \centering
    \subfloat[]{
        \includegraphics[width=0.48\columnwidth]
        {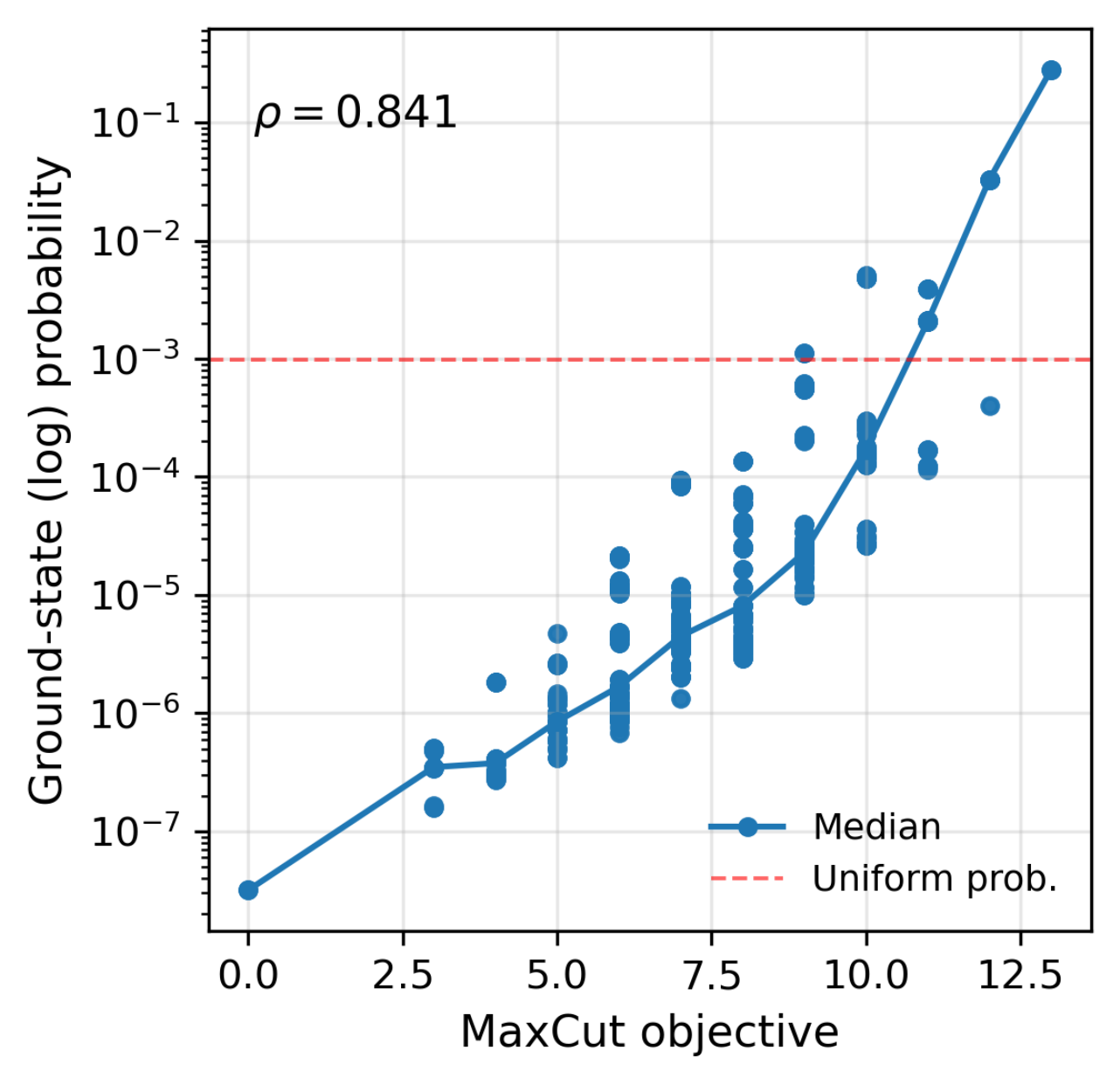}
        \label{fig:Spearman_n10_gamma05}
    }
    \hfill
    \subfloat[]{
        \includegraphics[width=0.48\columnwidth]
        {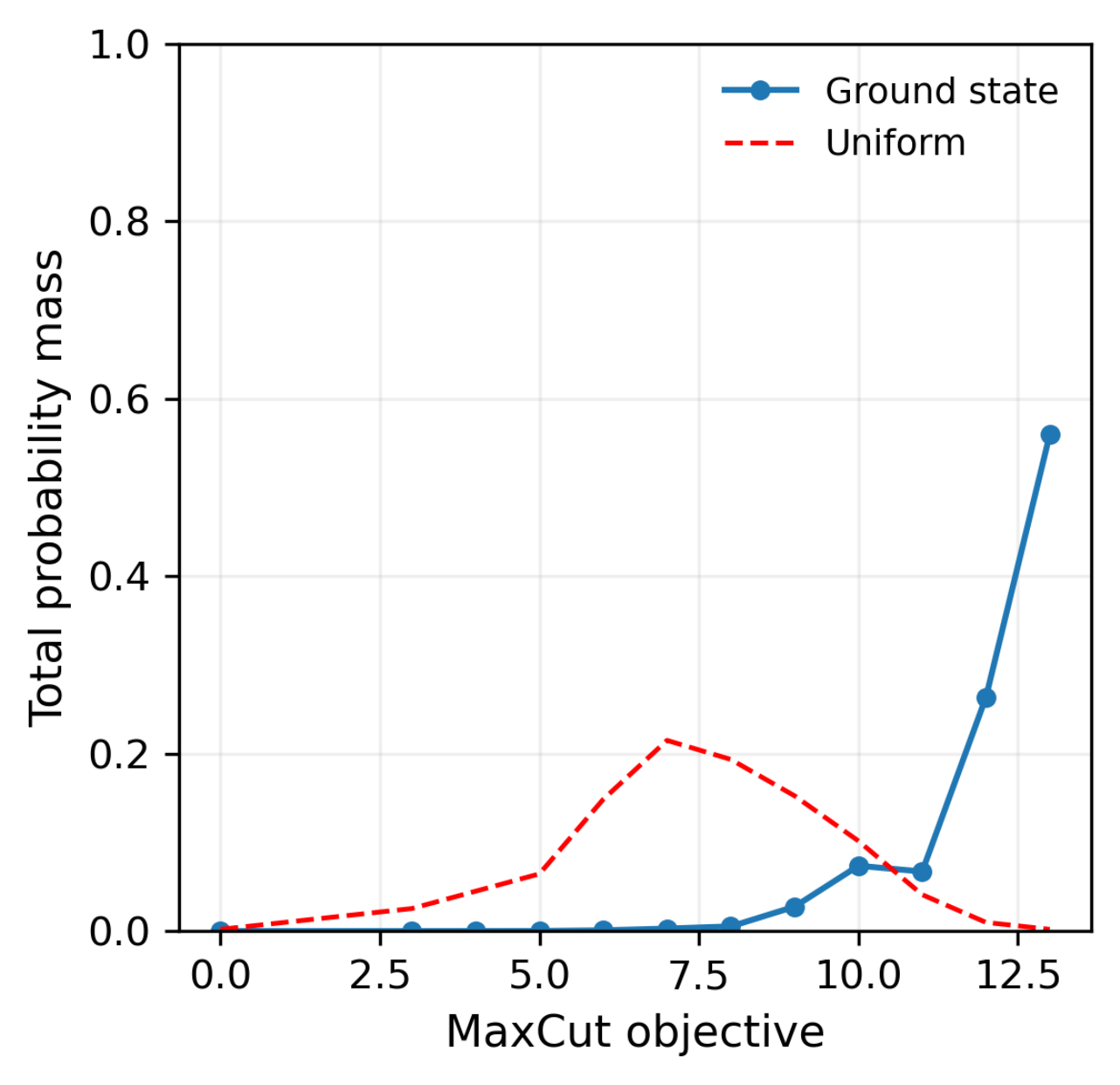}
        \label{fig:prob_obj_n10_gamma05}
    }
    \caption{
    Representative ground-state distribution for a weighted MaxCut instance with $n=10$ and $\gamma=0.5$, where the edge weights are independently sampled from $\mathrm{Unif}(0,1)$ using random seed $42$ and $\kappa_i$ is set to the weighted degree of vertex $i$.
    (a) Log-scaled ground-state probability of individual configurations versus objective value.
    The solid line indicates the median probability at each objective value, and the dashed line the uniform probability.
    The Spearman correlation coefficient is $\rho=0.841$.
    (b) Total probability mass aggregated by objective value, together with the corresponding uniform distribution.
    }
    \label{fig:prop1_example}
\end{figure}

Figure~\ref{fig:prop1_example} illustrates this behavior for a representative $3$-regular weighted MaxCut instance with $n=10$ and $\gamma=0.5$.
As shown in Fig.~\ref{fig:Spearman_n10_gamma05}, the ground-state probabilities of individual computational-basis configurations exhibit a clear positive correlation with the MaxCut objective value (Spearman correlation coefficient $\rho=0.841$), while configurations having the same objective value can still display different probabilities.
This spread is consistent with Proposition~\ref{prop:ground_state_amplitude}, which shows that the ground-state amplitude depends not only on the objective value itself but also on the weighted contribution from neighboring configurations.
Figure~\ref{fig:prob_obj_n10_gamma05} further shows the total probability mass aggregated by objective value.
Compared with the uniform distribution, the ground-state distribution assigns substantially more probability mass to high-quality configurations, especially near the optimum.
Additional numerical results for different system sizes and values of $\gamma$ are provided in Sec.~\ref{supp1} of the Supplementary Information.

This property motivates the use of $H_\gamma$ for Krylov-based quantum sampling.
While $H_C$ retains the objective information of the original COP, $H_X$ couples neighboring configurations and enables amplitude transfer across the solution space.
Consequently, unlike evolution generated solely by the diagonal cost Hamiltonian, Krylov evolution under $H_\gamma$ can modify the computational-basis sampling distribution while remaining informed by the underlying cost landscape.

\subsubsection{High-quality Sampling Guarantee}
\label{sec:high_quality_sampling}

Krylov-based quantum sampling obtains candidate configurations by measuring a finite collection of Krylov states, rather than by directly preparing the ground state.
The key observation is that an accurate Ritz approximation need not be physically prepared.
If such an approximation exists within the Krylov subspace, then the individual Krylov states collectively assign sufficient probability mass to high-quality configurations.
We show that, under suitable conditions on the reference state and the Krylov approximation, Krylov-based quantum sampling can efficiently sample a high-quality configuration with high probability.

\begin{definition}[$\delta$-optimality]
\label{def:delta_optimal}
Let $C^* := \min_z C_z$ denote the optimal classical cost.
For a tolerance $\delta>0$, the set of $\delta$-optimal configurations is defined as
\begin{equation}
    \mathcal{Q}_\delta
    :=
    \left\{
        z : C_z \le C^* + \delta
    \right\}.
\end{equation}
The corresponding projector onto the $\delta$-optimal subspace is
\begin{equation}
    \Pi_\delta
    :=
    \sum_{z\in\mathcal{Q}_\delta}
    |z\rangle\langle z|.
\end{equation}
Accordingly, for a quantum state $|\psi\rangle$, $\langle\psi|\Pi_\delta|\psi\rangle$ represents the probability mass assigned to configurations whose cost is within $\delta$ of the optimum.
\end{definition}

We now state a sampling guarantee for obtaining such high-quality configurations.
Let $E_0\le E_1\le\cdots\le E_{N-1}$ be the eigenvalues of $H_\gamma$ with corresponding orthonormal eigenstates $\ket{\phi_{0}}, \ket{\phi_{1}},\cdots, \ket{\phi_{N-1}}$. 
Define the spectral gaps $\Delta E_j:=E_j-E_0$, assuming $\Delta E_1>0$. 
Let
\begin{equation}
    |\psi_0\rangle
    =
    \sum_{j=0}^{N-1} c_j |\phi_j\rangle,
    \qquad
    c_0\neq 0
\end{equation}
be the eigenstate decomposition of the reference state.
We denote the operator norm of the mixing Hamiltonian by $\Lambda_X := \|H_X\|$.

\begin{theorem}[High-quality sampling guarantee]
\label{thm:high_quality_sampling}
For an odd positive integer $K$, consider the $K$ Krylov states
\begin{equation}
    |\psi_k\rangle
    =
    e^{-ikH_\gamma\Delta t}|\psi_0\rangle,
    \qquad
    k=0,\ldots,K-1,
\end{equation}
with $\Delta t=\pi/\Delta E_{N-1}$.
Define
\begin{equation}
    \varepsilon_K
    :=
    8\Delta E_{N-1}
    \frac{1-|c_0|^2}{|c_0|^2}
    \left(
        1+\frac{\pi\Delta E_1}{\Delta E_{N-1}}
    \right)^{-(K-1)}
\end{equation}
and
\begin{equation}
    \beta_{\delta,K}
    :=
    \left[
        \sqrt{
            \left[
                1-\left(\frac{\gamma\Lambda_X}{\delta}\right)^2
            \right]_+
        }
        -
        \sqrt{
            2\left(
                1-\sqrt{1-\frac{\varepsilon_K}{\Delta E_1}}
            \right)
        }
    \right]_+^2,
\end{equation}
where $[x]_+:=\max\{x,0\}$.
Suppose all $KM$ computational-basis measurements are mutually independent, with $M$ measurements performed on each of the $K$ Krylov states $\ket{\psi_{0}},..., \ket{\psi_{K-1}}$, and assume $\varepsilon_K<\Delta E_1.$
Then the probability of sampling at least one $\delta$-optimal bitstring, i.e., at least one sample in $\mathcal{Q}_{\delta}$, satisfies
\begin{equation}
    P_{\mathrm{succ}}
    \ge
    1-\exp\left(
        -M|c_0|^2\beta_{\delta,K}
    \right).
    \label{eq:high_quality_sampling}
\end{equation}
Consequently, if $\beta_{\delta,K}>0$, then for any $0<\eta<1$,
\begin{equation}
    M
    \ge
    \frac{\log(1/\eta)}
    {|c_0|^2\beta_{\delta,K}}
    \label{eq:sufficient_samples}
\end{equation}
samples per Krylov state are sufficient to obtain at least one $\delta$-optimal configuration with probability at least $1-\eta$.
\end{theorem}
Theorem~\ref{thm:high_quality_sampling} establishes a finite-sample guarantee for obtaining a high-quality configuration from computational-basis measurements of Krylov states, without explicitly preparing the corresponding Ritz state.
The strength of this guarantee depends on both the ground-state overlap $|c_0|^2=|\langle\phi_0|\psi_0\rangle|^2$ of the reference state and the factor $\beta_{\delta,K}$.
For fixed spectral properties and Krylov dimension, a larger ground-state overlap improves the guarantee in two ways.
First, $|c_0|^2$ directly strengthens the lower bound on the success probability for a fixed sampling budget.
Second, it reduces the finite-dimensional Krylov approximation error through
\begin{equation}
    \varepsilon_K
    \propto
    \frac{1-|c_0|^2}{|c_0|^2},
\end{equation}
thereby improving the quality of the low-energy approximation for a given Krylov dimension.

The factor $\beta_{\delta,K}$ further determines the strength of the success-probability bound through its dependence on the effective transverse-field strength $\gamma\Lambda_X$, the tolerance $\delta$, and the relative Krylov approximation error $\varepsilon_K/\Delta E_1$. 
For fixed $\gamma\Lambda_X/\delta$, a smaller relative approximation error yields a larger $\beta_{\delta,K}$ and hence a stronger sampling guarantee. 
In particular, as $\varepsilon_K/\Delta E_1$ approaches zero, $\beta_{\delta,K}$ approaches $[1-(\gamma\Lambda_X/\delta)^2]_+$.

Theorem~\ref{thm:high_quality_sampling} further implies a conditional polynomial sampling guarantee.
Specifically, if the ground-state overlap $|c_0|^2$ and $\beta_{\delta,K}$ are both lower-bounded by inverse-polynomial functions of the problem size, Eq.~\eqref{eq:sufficient_samples} implies that a polynomial number of measurements per Krylov state suffices to achieve a fixed target success probability. 
If the Krylov dimension $K$ also grows at most polynomially, the total number of computational-basis measurements $KM$ remains polynomial. 
Thus, under these conditions, high-quality configurations can be obtained with polynomial measurement complexity without explicitly preparing the corresponding Ritz state.

\begin{figure*}[!htbp]
    \centering
    \includegraphics[width=\textwidth]{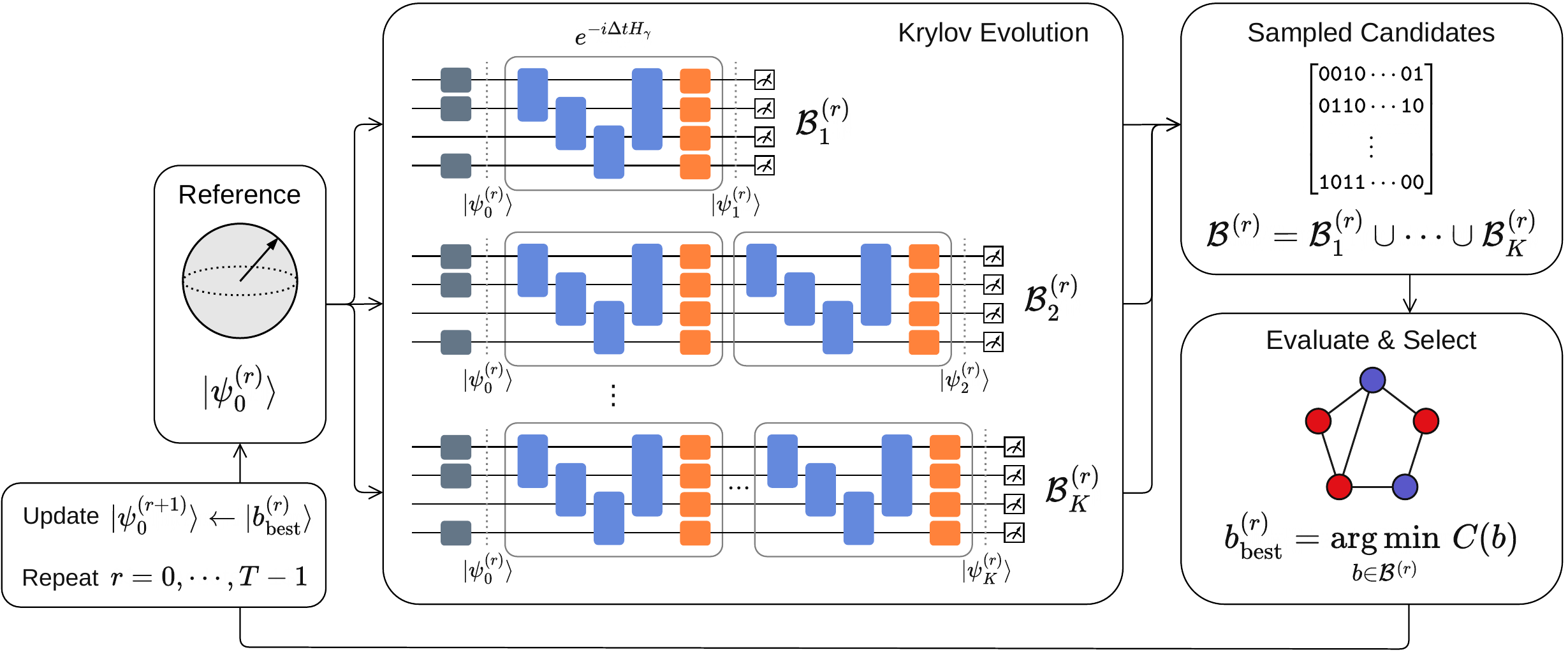}
    \caption{
    Schematic of Iterative Krylov-based Quantum Sampling (IKQS).
    At iteration $r$, the current reference state $|\psi_0^{(r)}\rangle$ is evolved under $H_\gamma$ to generate a collection of Krylov states.
    For computational-basis and uniform-superposition reference states, sampling is performed at $k=1,\ldots,K$, as illustrated.
    For a pretrained quantum reference state, such as an IQP state, sampling instead includes $k=0,\ldots,K-1$.
    Computational-basis measurements provide candidate configurations, whose objective values are evaluated classically.
    The best candidate configuration $b_{\mathrm{best}}^{(r)}$ is then used as the reference state for the next iteration.
    The procedure is repeated for $r=0,\ldots,T-1$.
    }
    \label{fig:ikqs}
\end{figure*}

\subsubsection{Trade-off in $\gamma$}
\label{sec:gamma_tradeoff}

The transverse-field strength $\gamma$ controls a trade-off between mixing computational-basis configurations and preserving the concentration of the ground-state distribution on high-quality configurations.
When the effective transverse-field scale $\gamma\Lambda_X$ is small, $H_\gamma=H_C-\gamma H_X$ remains close to the diagonal cost Hamiltonian $H_C$.
In the limit $\gamma\rightarrow 0$, the Krylov evolution only modifies the phases of computational-basis amplitudes and therefore cannot substantially redistribute the sampling probabilities.
A nonzero transverse field is thus necessary to explore configurations beyond those already supported by the reference state.

On the other hand, increasing $\gamma$ weakens the theoretical guarantee on the concentration of the ground-state distribution on high-quality configurations.
In particular, the factor
\begin{equation}
    \left[
        1-\left(\frac{\gamma\Lambda_X}{\delta}\right)^2
    \right]_+
\end{equation}
appearing in $\beta_{\delta,K}$ decreases with $\gamma$ for fixed $H_X$ and $\delta$.
Consistent with this trend, Fig.~\ref{fig:prob_obj} shows that the ground-state distribution becomes less concentrated on high-quality configurations and approaches the uniform distribution as $\gamma$ increases.
Thus, for fixed relative Krylov approximation error, increasing the transverse-field strength weakens the contribution of $\beta_{\delta,K}$ to the sampling guarantee.

The dependence on $\gamma$, however, is not limited to this explicit factor.
Since the spectrum of $H_\gamma$ and the ground-state overlap $|c_0|^2$ also depend on $\gamma$, changing $\gamma$ modifies the Krylov approximation error $\varepsilon_K$ and hence the overall sampling guarantee. 
Therefore, Theorem~\ref{thm:high_quality_sampling} does not prescribe a universally optimal value of $\gamma$.
Rather, the choice of $\gamma$ involves balancing stronger mixing, which facilitates exploration of neighboring configurations, against the theoretical concentration guarantee, which becomes weaker as the effective transverse-field scale increases.
This motivates selecting the transverse-field strength to balance exploration and concentration on high-quality configurations.
The proof of Theorem~\ref{thm:high_quality_sampling} is provided in Sec.~\ref{supp2} of the Supplementary Information.

{
\SetAlFnt{\small}
\SetAlCapFnt{\small}
\SetAlCapNameFnt{\small}
\SetAlgoVlined
\DontPrintSemicolon

\begin{algorithm}[!htbp]
\caption{Iterative Krylov-based Quantum Sampling}
\label{alg:ikqs}

\KwIn{$C$, $H_\gamma$, $|\psi_0^{(0)}\rangle$,
       $\Delta t$, $K$, $M$, $T$}
\KwOut{$b_{\mathrm{best}}$}

\For{$r=0,\ldots,T-1$}{

    $\mathcal{B}\gets\emptyset$,
    $\mathcal{I}\gets\{1,\ldots,K\}$\;

    \uIf{$|\psi_0^{(r)}\rangle = |b_{\mathrm{ref}}\rangle$
         \normalfont{ (computational-basis state)}}{
        $\mathcal{B}\gets\{b_{\mathrm{ref}}\}$\;
    }
    \ElseIf{$|\psi_0^{(r)}\rangle
              \neq |+\rangle^{\otimes n}$}{
        $\mathcal{I}\gets\{0,\ldots,K-1\}$\;
    }

    \BlankLine

    \For{$k\in\mathcal{I}$}{
        $|\psi_k^{(r)}\rangle
         \gets e^{-ik\Delta t H_\gamma}
         |\psi_0^{(r)}\rangle$\;

        $\mathcal{B}\gets\mathcal{B}\cup
         \operatorname{Sample}_M(|\psi_k^{(r)}\rangle)$\;
    }

    \BlankLine

    $b_{\mathrm{best}}\gets
     \arg\min_{b\in\mathcal{B}} C(b)$\;

    $|\psi_0^{(r+1)}\rangle
     \gets |b_{\mathrm{best}}\rangle$\;
}

\Return{$b_{\mathrm{best}}$}\;

\end{algorithm}
}

\subsection{Iterative Krylov-based Quantum Sampling}
\label{sec:ikqs}

The performance of Krylov-based quantum sampling depends critically on the choice of the reference state.
As shown in Theorem~\ref{thm:high_quality_sampling}, the sampling guarantee depends explicitly on the ground-state overlap $|\langle\phi_0|\psi_0\rangle|^2$.
A larger overlap not only strengthens the lower bound on the success probability, but also improves the finite-dimensional Krylov approximation.
As illustrated by the numerical results in Sec.~\ref{sec:kqs}, low-cost configurations tend to have larger probabilities in the ground-state distribution of $H_\gamma$.
This observation motivates the use of high-quality bitstrings as candidates for reference states with potentially favorable ground-state overlap.
Such reference states, however, are generally not known \emph{a priori} in combinatorial optimization.

Motivated by this observation, we introduce \emph{Iterative Krylov-based Quantum Sampling} (IKQS), which adaptively constructs the reference state from configurations discovered during sampling.
Because the objective value of each measured bitstring can be evaluated classically, IKQS uses solution quality as an accessible criterion for selecting the reference state for the next iteration.
In this way, the algorithm repeatedly feeds high-quality sampled configurations back into the subsequent Krylov evolution without requiring prior knowledge of a favorable reference state.

At iteration $r$, starting from a reference state $|\psi_0^{(r)}\rangle$, we consider the time-evolved states
\begin{equation}
    |\psi_k^{(r)}\rangle
    =
    e^{-ik\Delta t H_\gamma}
    |\psi_0^{(r)}\rangle.
    \label{eq:ikqs_krylov_states}
\end{equation}
In Theorem~\ref{thm:high_quality_sampling}, the time step is chosen as $\Delta t=\pi/\Delta E_{N-1}$.
In practice, we instead use
\begin{equation}
    \Delta t
    =
    \frac{\pi}{\sum_{\ell}|h_{\ell}|},
    \qquad
    H_\gamma=\sum_{\ell} h_{\ell}P_{\ell},
    \label{eq:practical_dt}
\end{equation}
where $P_\ell$ denotes a Pauli string. This choice provides a readily computable practical time scale without requiring spectral information about $H_\gamma$.
The Krylov indices used for sampling depend on the reference state. 
When the reference state is a computational-basis state, measurements at \(k=0\) are deterministic and provide no additional information. 
When the reference state is the uniform superposition \(|+\rangle^{\otimes n}\), measurements at \(k=0\) are equivalent to uniform random sampling and do not exploit the Krylov dynamics. 
Therefore, for both types of reference states, we perform \(M\) computational-basis measurements on each of the \(K\) evolved states with \(k=1,\ldots,K\). 
In the computational-basis case, the reference bitstring itself is also retained as a candidate. 
In contrast, when the reference state is a nonuniform quantum state, such as a pretrained IQP state or a pretrained QAOA state, its initial sampling distribution may already contain useful problem-specific information. 
We therefore include \(k=0\) and perform \(M\) measurements on each of the \(K\) states with \(k=0,\ldots,K-1\).
In all cases, the total number of quantum measurements per iteration is \(KM\).

Let $\mathcal{B}^{(r)}$ denote the resulting set of candidate configurations, including the reference bitstring whenever the reference is a computational-basis state.
The best candidate is selected according to
\begin{equation}
    b_{\mathrm{best}}^{(r)}
    =
    \arg\min_{b\in\mathcal{B}^{(r)}} C(b),
    \label{eq:ikqs_best}
\end{equation}
and is used as the reference state for the next iteration,
\begin{equation}
    |\psi_0^{(r+1)}\rangle
    \leftarrow
    |b_{\mathrm{best}}^{(r)}\rangle.
    \label{eq:ikqs_update}
\end{equation}
After the first update, the reference is therefore a computational-basis state corresponding to the best configuration retained from the previous iteration.
Since this reference bitstring is always included among the candidates, the best objective value cannot worsen across iterations,
\begin{equation}
    C\left(b_{\mathrm{best}}^{(r)}\right)
    \leq
    C\left(b_{\mathrm{best}}^{(r-1)}\right),
    \qquad r\geq 1.
\end{equation}
At each iteration, classical post-processing can optionally be applied to the selected configuration before updating the reference state.
This allows further improvement of solution quality through local search or enforcement of problem-specific constraints through feasibility recovery.
The framework can also be extended to multiple reference states to maintain broader exploration of the solution space. 
Specifically, we denote by $R$ the number of reference states maintained within each iteration.
Starting from a single initial reference state, we select the $R$ distinct configurations with the lowest objective values from the candidates obtained in the first iteration.
In subsequent iterations, Krylov evolution and sampling are performed independently for each reference state.
The resulting samples are combined with the current reference configurations, and the $R$ best distinct configurations are selected as the reference states for the next iteration.

Repeating this procedure creates a feedback loop between quantum sampling and classical evaluation.
Rather than optimizing continuous circuit parameters, IKQS adapts the starting point of Krylov dynamics using discrete configurations identified in previous iterations.
After the first update, the best configuration found so far serves as the reference for subsequent Krylov evolution, while the transverse-field term couples it to neighboring configurations in Hamming space and enables further exploration.

For problems such as MaxCut and Max-$k$-SAT, where every computational-basis configuration is feasible, uniform superposition $|+\rangle^{\otimes n}$ provides a simple initial reference state $|\psi_0^{(0)}\rangle=|+\rangle^{\otimes n}$.
More generally, IKQS can be initialized from a problem-informed quantum state, such as a pretrained parameterized quantum state, whose sampling distribution contains useful information about the solution space.
Unlike uniform initialization, sampling from a pretrained quantum reference state includes \(k=0\) to exploit its learned sampling distribution.
Figure~\ref{fig:ikqs} illustrates the overall workflow, and Algorithm~\ref{alg:ikqs} summarizes the IKQS procedure.

\section{Experiments}
\label{sec:experiments}

\begin{figure}[t]
    \centering
    \subfloat[\texttt{ibm\_kingston} Heron r2]{
        \includegraphics[height=0.5\columnwidth]
        {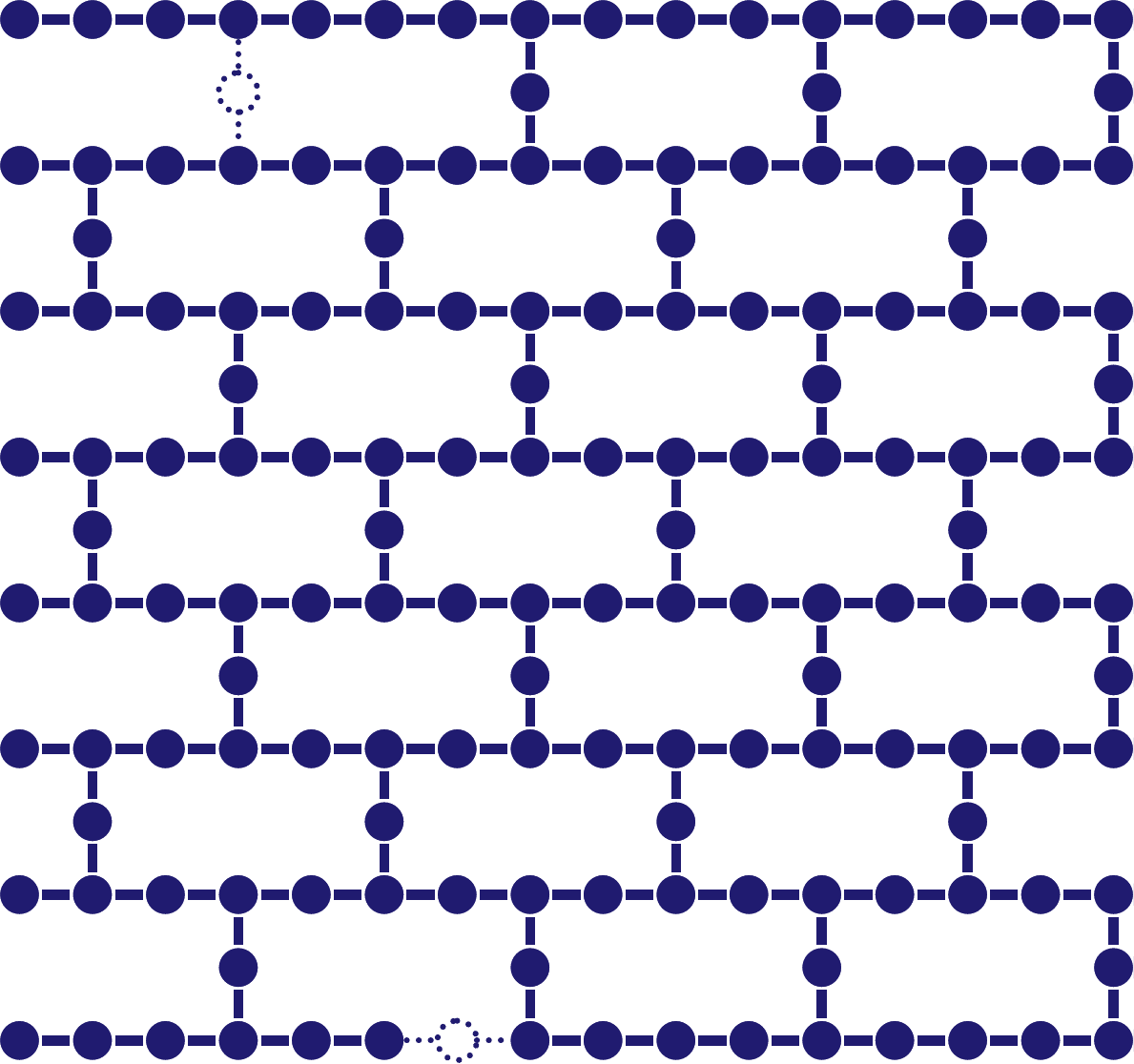}
        \label{fig:kingston_coupling_map}
    }
    \hfill
    \subfloat[\texttt{ibm\_yonsei} Nighthawk r2]{
        \includegraphics[height=0.5\columnwidth]
        {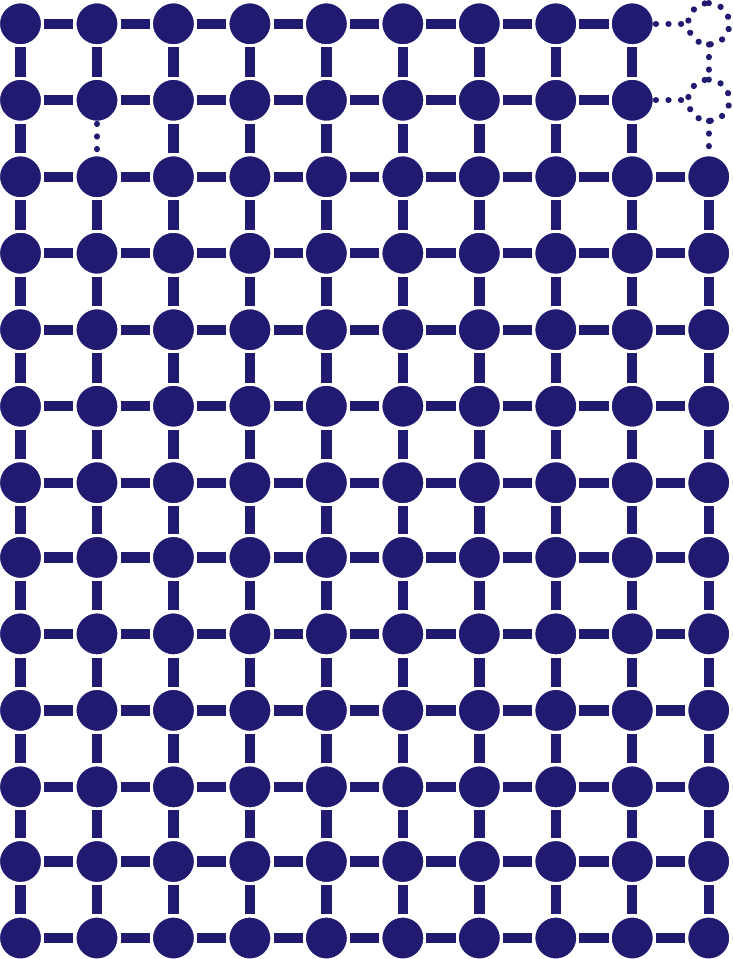}
        \label{fig:yonsei_coupling_map}
    }
    \caption{
    Coupling maps of the IBM quantum processors used for large-scale experiments.
    (a) The $156$-qubit \texttt{ibm\_kingston} Heron r2 processor.
    (b) The $120$-qubit \texttt{ibm\_yonsei} Nighthawk r2 processor.
    Qubits and connections indicated by dotted circles and dotted lines, respectively, are excluded due to relatively poor hardware performance.
    The remaining connectivity defines the $154$-vertex weighted MaxCut and MIS instances in (a) and the weighted Max-$2$-SAT instances with $118$ Boolean variables and $213$ clauses in (b).
    }
    \label{fig:coupling_maps}
\end{figure}

We evaluate IKQS on weighted MaxCut and weighted MIS instances with $n=16$, $32$, $64$, and $154$ vertices, and on weighted Max-$2$-SAT instances with $n=118$ Boolean variables.
All quantum simulations and hardware experiments are performed using \texttt{Qiskit}~\cite{javadiabhari2024qiskit}.
For $n=16$, $32$, and $64$, we consider randomly generated $3$-regular weighted graphs.
For $n=154$, we use a graph derived from the coupling map of \texttt{ibm\_kingston}
Heron r2 processor. Among the $156$ physical qubits, we exclude two qubits with relatively poor hardware performance and construct a $154$-vertex graph using the remaining qubits and their physical connectivity, as illustrated in Fig.~\ref{fig:kingston_coupling_map}.
For each graph instance, edge weights for MaxCut and vertex weights for MIS are drawn independently from $\mathrm{Unif}(0,1)$.
For MIS, we set the penalty coefficient to $\lambda = 1.1 \max_{i \in V} w_i$, satisfying the sufficient condition $\lambda > \max_{i \in V} w_i$ for the ground state of the cost Hamiltonian to represent a maximum-weight independent set.

For Max-$2$-SAT, we construct problem instances based on the coupling map of \texttt{ibm\_yonsei} Nighthawk r2 processor, which features a $12\times10$ square-lattice connectivity.
Among the $120$ physical qubits, we exclude two qubits and one additional connection with relatively poor hardware performance, as illustrated in Fig.~\ref{fig:yonsei_coupling_map}.
Each of the remaining $118$ qubits is associated with a Boolean variable, and each of the $213$ remaining connections defines a clause involving the two corresponding variables.
To exclude satisfiable instances, which can be solved in polynomial time, we fix the literal signs of eight clauses on two square plaquettes sharing a variable $x_v$, such that satisfying all four clauses on one plaquette requires $x_v=0$, while satisfying those on the other requires $x_v=1$.
All remaining literal signs are assigned independently at random, and clause weights are drawn independently and uniformly from $\{1,\ldots,10\}$.

To maintain a consistent relative scale between the cost and mixing terms across different instances, we normalize the cost Hamiltonian $H_C$ and the mixer Hamiltonian $H_X$ independently. 
Specifically, writing $H_C=\sum_{\alpha}c_{\alpha}P_{\alpha}$, its operator norm satisfies $\|H_C\|\leq\sum_{\alpha}|c_{\alpha}|$.
Since computing the exact operator norm of $H_C$ can be computationally intractable for large COPs, we instead use this efficiently computable upper bound. 
In contrast, the operator norm of $H_X$ is exactly given by $\|H_X\|=\sum_{i=1}^{n}|\kappa_i|$, since all Pauli-$X$ terms commute. 
Accordingly, we define the normalized sampling Hamiltonian as
\begin{equation}
    H_{\gamma}
    =
    \frac{H_C}{\sum_{\alpha}|c_{\alpha}|}
    -
    \gamma\frac{H_X}{\sum_{i=1}^{n}|\kappa_i|},
    \quad
    H_X
    =
    \sum_{i=1}^{n}\kappa_i X_i
    \label{eq:normalized_sampling_hamiltonian}
\end{equation}
For weighted MaxCut, we set $\kappa_i=\sum_{j:(i,j)\in E}w_{ij}$, corresponding to the weighted degree of vertex $i$.
For weighted MIS, we use $\kappa_i=w_i$, the weight of vertex $i$.
For weighted Max-$2$-SAT, we use a uniform transverse field with $\kappa_i=1$ for all $i$.
Throughout all experiments, we fix $\gamma=0.5$.
This normalization ensures that the operator norms of both normalized Hamiltonians are bounded by unity, reducing instance-dependent variations in their scales and allowing us to use a fixed value of $\gamma$ across different problem types and sizes.

To implement the Krylov evolution on quantum hardware, we approximate the time-evolution operator using a first-order Lie--Trotter product formula,
\begin{equation}
    e^{-i\Delta t H_\gamma}
    \approx
    U_\gamma
    :=
    e^{i\frac{\gamma\Delta t}{\sum_i|\kappa_i|}H_X}
    e^{-i\frac{\Delta t}{\sum_\alpha|c_\alpha|}H_C}.
    \label{eq:trotter_evolution}
\end{equation}
The $k$th Krylov state is then approximated by $|\psi_k\rangle\approx U_\gamma^k|\psi_0\rangle$.
Thus, the preparation of the $k$th Krylov state consists of $k$ repetitions of alternating cost and mixing Hamiltonian evolution layers.

We consider two choices of initial reference states for IKQS: the uniform superposition state $|+\rangle^{\otimes n}$ (Unif-IKQS) and a classically optimized IQP state (IQP-IKQS). 
The latter is obtained using \texttt{IQPopt}~\cite{armengol2026iqpopt}, which enables efficient classical training of parameterized IQP circuits through Monte Carlo estimation of Pauli-$Z$ expectation values, without requiring quantum measurements during optimization. 
For each problem instance, the IQP circuit parameters are optimized to minimize the expectation value of the corresponding cost Hamiltonian, providing a problem-informed initial reference state for subsequent Krylov-based sampling.
Further details of the IQP circuit construction and classical training procedure are provided in Sec.~\ref{supp4} of the Supplementary Information.

We compare IKQS with several classical and quantum baselines. 
The classical baselines include random sampling without replacement (Random), Goemans--Williamson (GW) algorithm~\cite{Goemans1995gw} for MaxCut, and simulated annealing (SA)~\cite{Kirkpatrick1983sa}.
For Random, we uniformly sample bitstrings without replacement from the solution space, using the same sampling budget as IKQS for each problem size. 
The GW algorithm solves a semidefinite programming (SDP) relaxation of the weighted MaxCut problem, followed by random hyperplane rounding to obtain a binary solution.
SA explores the solution space by probabilistically accepting worse solutions, with the acceptance probability decreasing as the temperature is lowered to facilitate convergence toward high-quality solutions. 
For SA, we fix the number of proposed moves at each temperature to the number of vertices and increase the number of temperatures until the approximation ratio converges.
Detailed results for different temperature schedules and the criteria used to select the schedule are provided in Sec.~\ref{supp3} of the Supplementary Information.

For quantum baselines, we consider three variants of the QAOA. 
The first, denoted QAOA-mps, independently optimizes QAOA parameters for each problem instance using the matrix product state simulator \texttt{mps-juliQAOA}~\cite{feeney2025mpsjuliqaoa}.
We set the number of QAOA layers equal to the Krylov dimension used in IKQS to provide a comparable number of evolution layers. 
The MPS bond dimension is set to the number of qubits, with a truncation cutoff of $10^{-8}$ and a maximum of $1000$ objective-function evaluations. 
The second variant, QAOA-transfer, optimizes the parameters on an instance from the same graph class and transfers these parameters to the target instances without additional optimization.
Previous studies have demonstrated that optimized QAOA parameters can be effectively transferred between graph instances with similar structural properties~\cite{9605328, 10.3389/frqst.2023.1200975}.
The third variant, QAOA-real, performs parameter optimization directly on quantum hardware for each instance, using $1024$ shots per expectation-value evaluation and a maximum of $20$ optimization iterations. 
For all QAOA variants, the final sampling is performed on IBM quantum hardware using the same sampling budget as IKQS.

We also investigated the effect of classical post-processing on optimization performance.
For IKQS, classical post-processing is applied to the selected configurations at each iteration before updating the reference states.
For MaxCut and Max-$2$-SAT, we employ a greedy single-bit-flip local search. 
Starting from a sampled bitstring, we evaluate all possible single-bit flips and select the one producing the largest improvement in the objective value. 
This procedure is repeated until no improving single-bit flip remains. 
For MIS, where measurements may produce configurations that violate the independence constraints, we employ a randomized feasibility-recovery procedure. 
Whenever two adjacent vertices are simultaneously selected, one of them is randomly removed. 
This process is repeated until all independence constraints are satisfied. 
We report results both with and without the corresponding classical post-processing procedures to assess their contribution to the overall optimization performance.

To quantify solution quality, we define the approximation ratio as
\begin{equation}
    \mathrm{Approx.~Ratio}(b_{\mathrm{alg}})
    =
    \frac{f(b_{\mathrm{alg}})}{f(b^{*})},
    \label{eq:approximation_ratio}
\end{equation}
where $f(b_{\mathrm{alg}})$ denotes the maximization objective value of the solution obtained by an algorithm, and $f(b^{*})$ denotes the optimal objective value.
For $n=16$, we obtain the exact optimal value by exhaustive enumeration.
For larger instances, we use efficiently computable upper bounds on the optimal objective value, yielding a lower bound on the true approximation ratio.
For MaxCut, we use the sum of all edge weights, which is exact for bipartite graphs.
For MIS, we use the optimal value of the linear programming (LP) relaxation, which is also exact for bipartite graphs.
Consequently, the reported approximation ratios for the $154$-vertex weighted MaxCut and MIS instances are computed with respect to the exact optimal values.
For Max-$2$-SAT, we use the upper bound
\begin{equation}
    U_{\mathrm{SAT}}
    =
    \sum_{c\in\mathcal{C}} w_c
    -
    \min_{c\in\mathcal{C}_{\mathrm{forced}}} w_c,
\end{equation}
where $\mathcal{C}_{\mathrm{forced}}$ denotes the set of eight clauses forming the two conflicting implication cycles.
This bound follows from the fact that at least one of these clauses must be unsatisfied.
For each problem size, we evaluate $30$ independently generated instances for $n=16$ and $32$, and $10$ instances for $n=64$, $118$, and $154$.
All reported results are expressed as the mean and standard deviation across problem instances.
The experimental configurations for IKQS on IBM quantum hardware, including the number of shots per circuit, Krylov dimension, number of iterations, and total sampling budget, are summarized in Table~\ref{tab:experimental_config}.

\begin{table}[!htbp]
\centering
\caption{Experimental configurations for IKQS on IBM quantum hardware. 
The total shot budget is calculated as the product of shots per circuit, Krylov dimension, and the number of iterations.}
\label{tab:experimental_config}
\footnotesize
\setlength{\tabcolsep}{7pt}
\renewcommand{\arraystretch}{1.1}
\begin{tabular}{lrrrrr}
\toprule
Task & $n$ & \makecell[r]{Shots per\\circuit} & \makecell[r]{Krylov\\dim.} &
Iterations & Total shots \\
\midrule
\multirow{4}{*}{MaxCut}
 & 16  & 64     & 4 & 8  & 2,048 \\
 & 32  & 32,768 & 4 & 8  & 1,048,576 \\
 & 64  & 65,536 & 4 & 16 & 4,194,304 \\
 & 154 & 65,536 & 8 & 16 & 8,388,608 \\
\midrule
\multirow{4}{*}{MIS}
 & 16  & 16     & 4 & 8  & 512 \\
 & 32  & 4,096  & 4 & 8  & 131,072 \\
 & 64  & 32,768 & 4 & 16 & 2,097,152 \\
 & 154 & 65,536 & 8 & 16 & 8,388,608 \\
\midrule
\multirow{1}{*}{Max-$2$-SAT}
 & 118 & 65,536 & 8 & 16 & 8,388,608 \\
\bottomrule
\end{tabular}
\end{table}

\subsection{$16$, $32$, $64$-vertex weighted MaxCut}
\label{subsec:maxcut}

\begin{figure}[!htbp]
    \centering
    \includegraphics[width=\linewidth]{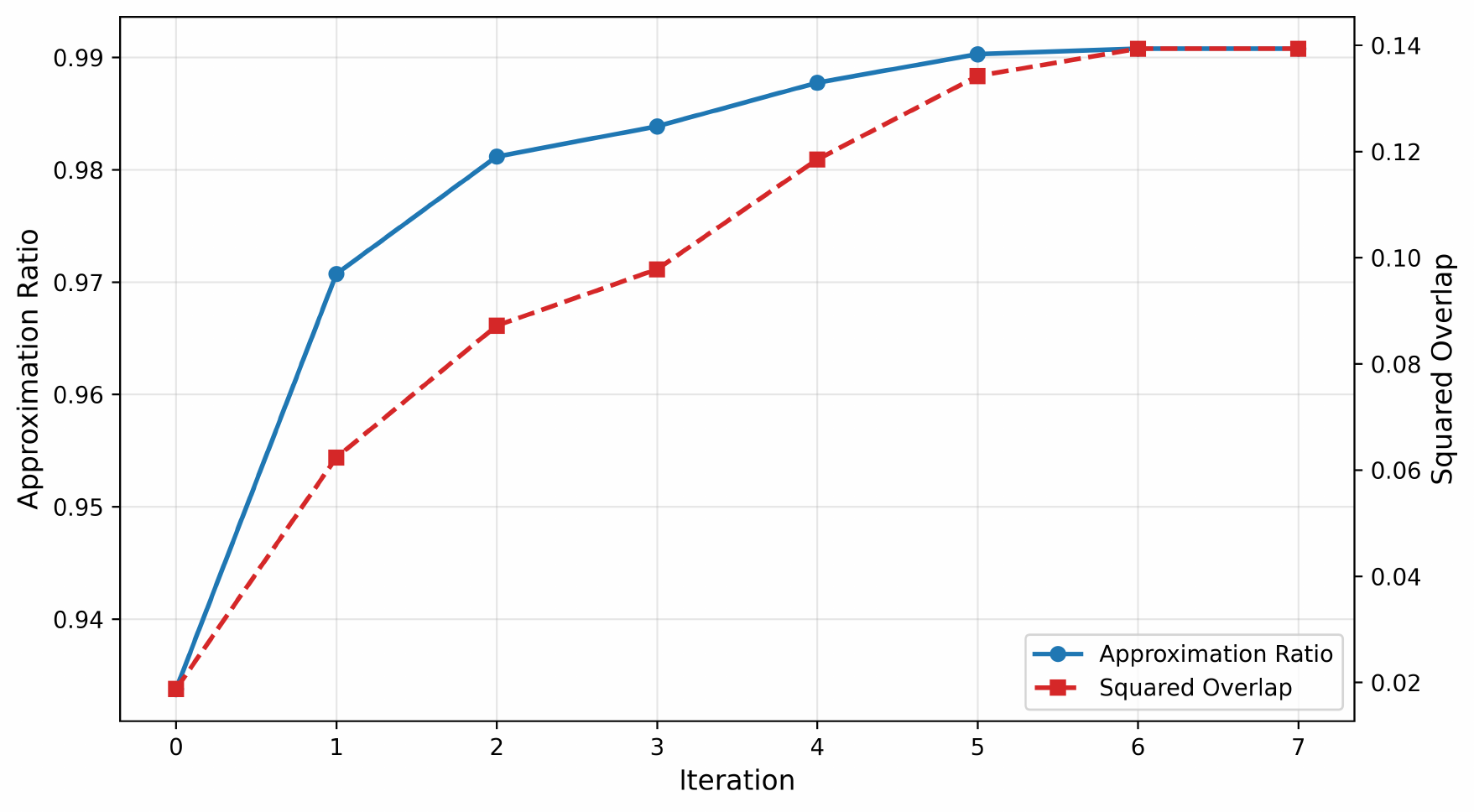}
    \caption{Evolution of the approximation ratio and squared ground-state overlap over successive IKQS iterations in noiseless simulation of the $16$-qubit $3$-regular weighted MaxCut problem, averaged over 30 problem instances.
    The solid blue line (left axis) represents the approximation ratio of the best solution obtained at each iteration, while the dashed red line (right axis) represents the squared overlap $|\langle\phi_0|\psi_0^{(r)}\rangle|^2$ between the reference state and the ground state of the sampling Hamiltonian $H_\gamma$.}
    \label{fig:approx_ratio_overlap_byiter}
\end{figure}

We first evaluate IKQS on weighted MaxCut instances defined on random 3-regular graphs with $16$, $32$, and $64$ vertices. 
A key motivation for IKQS is to adaptively construct a favorable reference state, since the effectiveness of Krylov-based sampling depends on its overlap with the ground state of the sampling Hamiltonian. 
Figure~\ref{fig:approx_ratio_overlap_byiter} illustrates the effect of iterative reference-state updates, showing that the ground-state overlap tends to increase over successive iterations, accompanied by improvements in the approximation ratio.
We further investigate the effect of the number of reference states through noiseless simulations on $16$-vertex instances.
When multiple reference states are used, the sampling budget per iteration is distributed equally among the reference states.
In addition to Unif-IKQS and IQP-IKQS, we consider a pretrained QAOA state as the initial reference state (QAOA-IKQS).
As shown in Table~\ref{tab:maxcut_noiseless}, all three IKQS variants achieve near-optimal performance with four reference states.
With a single reference state, IQP-IKQS achieves the highest mean performance among the three variants.
In all subsequent comparative experiments, we use a single reference state ($R=1$) and focus on Unif-IKQS and IQP-IKQS, excluding QAOA-IKQS due to its greater circuit depth.

\begin{table}[!htbp]
\centering
\caption{
Noiseless simulation results of IKQS on 16-vertex weighted MaxCut instances defined on random $3$-regular graphs, evaluated with varying numbers of reference states.
Results are reported as mean $\pm$ standard deviation over $30$ instances.
}
\label{tab:maxcut_noiseless}
\footnotesize
\setlength{\tabcolsep}{5pt}
\renewcommand{\arraystretch}{1.2}
\begin{tabular}{lccc}
\toprule
 & \multicolumn{3}{c}{Number of reference states ($R$)} \\
\cmidrule(lr){2-4}
Method & 1 & 2 & 4 \\
\midrule
Unif-IKQS
 & $0.9908\pm0.0140$
 & $0.9964\pm0.0090$
 & $0.9994\pm0.0024$ \\
QAOA-IKQS
 & $0.9917\pm0.0119$
 & $0.9874\pm0.0223$
 & $0.9973\pm0.0079$ \\
IQP-IKQS
 & $0.9959\pm0.0092$
 & $0.9963\pm0.0081$
 & $0.9988\pm0.0028$ \\
\bottomrule
\end{tabular}
\end{table}

Table~\ref{tab:maxcut_small} compares the hardware results with classical and quantum baselines. 
For $16$-vertex instances, SA performs best before local search, whereas Unif-IKQS achieves the highest approximation ratio after refinement. 
For $32$-vertex instances, IKQS becomes comparable to SA and GW after local search and outperforms the QAOA variants. 
For $64$-vertex instances, IQP-IKQS achieves the best performance both before and after local search, outperforming GW and SA. 
Overall, these results demonstrate that IKQS can generate competitive solutions on noisy quantum hardware, with classical local search further improving the solution quality.

\begin{table*}[!htbp]
\centering
\caption{
Performance comparison on weighted MaxCut instances defined on random 3-regular graphs with edge weights sampled from $\mathrm{Unif}(0,1)$. 
Results are reported as mean $\pm$ standard deviation over 30 instances for $n=16,32$ and 10 instances for $n=64$.
The best mean value in each column is highlighted in bold.
Due to computational and experimental resource limitations, QAOA experiments on a $32$-qubit real device and all $64$-qubit QAOA experiments were omitted. 
}
\label{tab:maxcut_small}
\footnotesize
\setlength{\tabcolsep}{5pt}
\renewcommand{\arraystretch}{1.2}
\begin{tabular}{lcccccc}
\toprule
 & \multicolumn{2}{c}{$n=16$}
 & \multicolumn{2}{c}{$n=32$}
 & \multicolumn{2}{c}{$n=64$} \\
\cmidrule(lr){2-3}
\cmidrule(lr){4-5}
\cmidrule(lr){6-7}
Method & Without Local Search & With Local Search & Without Local Search & With Local Search & Without Local Search & With Local Search \\
\midrule
Random
 & $0.9499\pm0.0285$ & $0.9709\pm0.0295$
 & $0.8761\pm0.0183$ & $0.9147\pm0.0281$
 & $0.7859\pm0.0112$ & $0.8961\pm0.0142$ \\ 
GW
 & $0.9774\pm0.0260$ & $0.9902\pm0.0182$
 & $0.9131\pm0.0359$ & $0.9289\pm0.0213$
 & $0.9128\pm0.0241$ & $0.9272\pm0.0212$ \\
SA
 & $\mathbf{0.9952\pm0.0112}$ & $0.9965\pm0.0105$
 & $\mathbf{0.9321\pm0.0185}$ & $\mathbf{0.9332\pm0.0177}$
 & $0.9172\pm0.0156$ & $0.9258\pm0.0139$ \\
QAOA-mps
 & $0.9633\pm0.0338$ & $0.9857\pm0.0246$
 & $0.8824\pm0.0328$ & $0.9043\pm0.0282$
 & -- & -- \\
QAOA-transfer
 & $0.9489\pm0.0327$ & $0.9773\pm0.0292$
 & $0.8761\pm0.0215$ & $0.9060\pm0.0269$
 & -- & -- \\
QAOA-real
 & $0.9485\pm0.0344$ & $0.9816\pm0.0241$
 & -- & --
 & -- & -- \\
\midrule
Unif-IKQS
 & $0.9703\pm0.0249$ & $\mathbf{0.9982\pm0.0051}$
 & $0.8835\pm0.0150$ & $0.9315\pm0.0166$
 & $0.9203\pm0.0076$ & $0.9241\pm0.0135$ \\
IQP-IKQS
 & $0.9544\pm0.0284$ & $0.9960\pm0.0141$
 & $0.8835\pm0.0218$ & $0.9312\pm0.0186$
 & $\mathbf{0.9255\pm0.0129}$ &
   $\mathbf{0.9316\pm0.0159}$ \\
\bottomrule
\end{tabular}
\end{table*}

\subsection{$154$-vertex weighted MaxCut}
\label{subsec:maxcut_154}

To investigate the applicability of IKQS to large-scale quantum hardware, we consider weighted MaxCut instances on the 154-vertex graph derived from the coupling map of \texttt{ibm\_kingston} Heron r2 processor, as described above and illustrated in Fig.~\ref{fig:kingston_coupling_map}.

Table~\ref{tab:maxcut_large} summarizes the experimental results. 
IQP-IKQS outperforms Unif-IKQS and achieves performance comparable to SA before local search, while GW finds the optimal solution. 
The latter is explained by the bipartite structure of the coupling graph, which allows all edges to be cut simultaneously, making the semidefinite relaxation exact. 
Although IKQS does not outperform the best classical baseline in this setting, the results demonstrate its applicability to a $154$-qubit system on current quantum hardware.
At this scale, the computational and measurement overhead associated with variational parameter optimization makes conventional QAOA experiments impractical under our available resources. 
In contrast, IKQS avoids iterative variational parameter optimization, enabling its implementation on large-scale quantum hardware.

\begin{table}[!htbp]
\centering
\caption{
Performance comparison on $154$-vertex weighted MaxCut instances defined by the \texttt{ibm\_kingston} Heron r2 processor coupling graph.
Results are reported as mean $\pm$ standard deviation over $10$ instances. 
The best mean value in each column is highlighted in bold.
}
\label{tab:maxcut_large}
\footnotesize
\setlength{\tabcolsep}{12pt}
\renewcommand{\arraystretch}{1.2}
\begin{tabular}{lcc}
\toprule
Method & Without Local Search & With Local Search \\
\midrule
Random
 & $0.7260\pm0.0085$ & $0.9333\pm0.0127$ \\
GW
 & $\mathbf{1.0000\pm0.0000}$
 & $\mathbf{1.0000\pm0.0000}$ \\
SA
 & $0.9552\pm0.0074$ & $0.9677\pm0.0059$ \\
\midrule
Unif-IKQS
 & $0.9057\pm0.0151$ & $0.9432\pm0.0103$ \\
IQP-IKQS
 & $0.9573\pm0.0121$ & $0.9596\pm0.0104$ \\
\bottomrule
\end{tabular}
\end{table}

\begin{table*}[!htbp]
\centering
\caption{
Performance comparison on weighted MIS instances defined on random $3$-regular graphs with vertex weights sampled from $\mathrm{Unif}(0,1)$.
Results are reported as mean $\pm$ standard deviation over 30 instances for $n=16,32$ and $10$ instances for $n=64$.
The best mean value in each column is highlighted in bold.
Due to computational limitations, QAOA experiments on a $32$-qubit real device and all $64$-qubit QAOA experiments were omitted. 
}
\label{tab:mis_small}
\footnotesize
\setlength{\tabcolsep}{5pt}
\renewcommand{\arraystretch}{1.2}
\begin{tabular}{lcccccc}
\toprule
 & \multicolumn{2}{c}{$n=16$}
 & \multicolumn{2}{c}{$n=32$}
 & \multicolumn{2}{c}{$n=64$} \\
\cmidrule(lr){2-3}
\cmidrule(lr){4-5}
\cmidrule(lr){6-7}
Method
 & Without Recovery & With Recovery
 & Without Recovery & With Recovery
 & Without Recovery & With Recovery \\
\midrule
Random
 & $0.7314\pm0.1034$ & $0.9278\pm0.0499$
 & $0.3381\pm0.2586$ & $0.8835\pm0.0379$
 & $0.0000\pm0.0000$ & $0.8773\pm0.0168$ \\
SA
 & -- & $0.9779\pm0.0357$
 & -- & $0.9890\pm0.0241$
 & -- & $0.9816\pm0.0124$ \\
QAOA-mps
 & $0.8346\pm0.1385$ & $0.9620\pm0.0472$
 & $0.7747\pm0.0597$ & $0.9308\pm0.0294$
 & -- & -- \\
QAOA-transfer
 & $0.9371\pm0.0547$ & $0.9806\pm0.0277$
 & $0.7128\pm0.0773$ & $0.9396\pm0.0329$
 & -- & -- \\
QAOA-real
 & $0.7447\pm0.1176$ & $0.9691\pm0.0419$
 & -- & --
 & -- & -- \\
\midrule
Unif-IKQS
 & $0.9070\pm0.0656$ & $\mathbf{0.9958\pm0.0142}$
 & $0.9687\pm0.0465$ & $\mathbf{0.9906\pm0.0236}$
 & $0.9385\pm0.0341$ & $\mathbf{0.9930\pm0.0057}$ \\
IQP-IKQS
 & $\mathbf{0.9525\pm0.0820}$ & $0.9909\pm0.0227$
 & $\mathbf{0.9778\pm0.0362}$ & $0.9900\pm0.0262$
 & $\mathbf{0.9638\pm0.0256}$ & $0.9911\pm0.0083$ \\
\bottomrule
\end{tabular}
\end{table*}

\subsection{$16$, $32$, $64$-vertex weighted MIS}
\label{subsec:mis}

We next evaluate IKQS on weighted MIS instances defined on random $3$-regular graphs with $16$, $32$, and $64$ vertices.
Unlike MaxCut, where every bitstring represents a feasible solution, MIS requires the selected vertices to satisfy the independence constraints. 
Consequently, bitstrings sampled from quantum circuits may contain constraint violations.
Without feasibility recovery, only feasible bitstrings are retained as candidate solutions, while infeasible bitstrings are discarded. 
To ensure that the candidate set is nonempty even when no feasible solution is observed within the sampling budget, we include the all-zero bitstring, which is always feasible, as a trivial candidate. 
This convention is applied to all sampling-based methods.
In particular, random sampling without recovery for $n=64$ fails to produce feasible solutions within the given shot budgets, resulting in an approximation ratio of $0.0$. 
In contrast, SA is designed to maintain feasibility throughout its search and always returns a feasible solution, and therefore, a separate result without recovery is not reported. 
For sampling-based methods, we additionally apply the feasibility-recovery procedure described above and evaluate the approximation ratios both before and after recovery. 
The experimental configurations are summarized in Table~\ref{tab:experimental_config}.

Table~\ref{tab:mis_small} compares the performance of IKQS with classical and quantum baselines on IBM quantum hardware.
For $16$-vertex instances, IQP-IKQS achieves the highest approximation ratio before recovery, outperforming the evaluated QAOA variants and random sampling. 
After recovery, both IKQS variants achieve near-optimal performance, with Unif-IKQS obtaining the highest approximation ratio.
For $32$-vertex instances, IQP-IKQS again achieves the best performance before recovery, while Unif-IKQS achieves the highest approximation ratio after recovery, slightly outperforming SA. 
These results indicate that IKQS can generate high-quality solutions even without explicit variational parameter optimization.
For $64$-vertex instances, IQP-IKQS outperforms Unif-IKQS before recovery, and both variants achieve similar approximation ratios after recovery, outperforming SA.
Overall, feasibility recovery consistently improves the solution quality, demonstrating that IKQS can effectively identify promising configurations that can be converted into high-quality feasible solutions through classical post-processing.

\subsection{$154$-vertex weighted MIS}
\label{subsec:mis_154}

We investigate the scalability of IKQS on $154$-vertex weighted MIS instances constructed from the coupling map of \texttt{ibm\_kingston} Heron r2 processor, using the same graph topology as in the $154$-vertex MaxCut experiments.
The sampling configurations are summarized in Table~\ref{tab:experimental_config}.

\begin{table}[!htbp]
\centering
\caption{
Performance comparison on $154$-vertex weighted MIS instances defined by the \texttt{ibm\_kingston} Heron r2 coupling graph.
Results are reported as mean $\pm$ standard deviation over 10 instances. 
The best mean value in each column is highlighted in bold.
}
\label{tab:mis_large}
\footnotesize
\setlength{\tabcolsep}{12pt}
\renewcommand{\arraystretch}{1.2}
\begin{tabular}{lcc}
\toprule
Method & Without Recovery & With Recovery \\
\midrule
Random
 & $0.0000\pm0.0000$ & $0.7457\pm0.0073$ \\
SA
 & -- & $\mathbf{0.9896\pm0.0074}$ \\
\midrule
Unif-IKQS
 & $0.7451\pm0.0216$
 & $0.9502\pm0.0229$ \\
IQP-IKQS
 & $0.8903\pm0.0368$
 & $0.9504\pm0.0144$ \\
\bottomrule
\end{tabular}
\end{table}

As shown in Table~\ref{tab:mis_large}, both IKQS variants substantially outperform random sampling, with IQP-IKQS achieving a higher approximation ratio than Unif-IKQS, while remaining below the performance of SA.
These results demonstrate that IKQS, combined with problem-informed initialization and lightweight classical post-processing, can generate near-optimal solutions for weighted MIS instances using $154$ qubits on a current quantum processor.
While the computational overhead of variational parameter optimization makes conventional QAOA experiments impractical at this scale under our available resources, IKQS can be implemented without such optimization.
Together, these findings highlight the potential of combining iterative Krylov-based quantum sampling with classical post-processing for large-scale constrained combinatorial optimization problems.

\subsection{$118$-variable weighted Max-$2$-SAT}
\label{subsec:max2sat_118}

Finally, we evaluate IKQS on weighted Max-$2$-SAT instances with $118$ Boolean variables and $213$ clauses, constructed based on the coupling map of \texttt{ibm\_yonsei} Nighthawk r2 processor, as illustrated in Fig.~\ref{fig:yonsei_coupling_map}.
To investigate the respective contributions of problem-informed reference state preparation and IKQS, we additionally perform an ablation study by directly sampling from classically optimized IQP states on the quantum processor, without subsequent Krylov evolution or iterative updates.
The sampling configurations are summarized in Table~\ref{tab:experimental_config}.

\begin{table}[!htbp]
\centering
\caption{
Performance comparison on $118$-variable weighted Max-$2$-SAT instances constructed based on the coupling map of the \texttt{ibm\_yonsei} Nighthawk r2 processor.
Results are reported as mean $\pm$ standard deviation over 10 instances.
The best mean value in each column is highlighted in bold.
}
\label{tab:max2sat_large}
\footnotesize
\setlength{\tabcolsep}{12pt}
\renewcommand{\arraystretch}{1.2}
\begin{tabular}{lcc}
\toprule
Method & Without Local Search & With Local Search \\
\midrule
Random
 & $0.9074\pm0.0085$ & $0.9801\pm0.0046$ \\
SA
 & $0.9816\pm0.0066$ & $0.9880\pm0.0068$ \\
IQP
 & $0.9198\pm0.0135$ & $0.9832\pm0.0048$ \\
\midrule
Unif-IKQS
 & $0.9790\pm0.0102$
 & $0.9828\pm0.0078$ \\
IQP-IKQS
 & $\mathbf{0.9860\pm0.0065}$
 & $\mathbf{0.9897\pm0.0068}$ \\
\bottomrule
\end{tabular}
\end{table}

As shown in Table~\ref{tab:max2sat_large}, neither IQP sampling alone nor Unif-IKQS surpasses SA.
In contrast, combining the two components in IQP-IKQS achieves the highest mean approximation ratio among the evaluated methods, both with and without local search.
This comparison highlights the complementary roles of problem-informed reference-state preparation and iterative Krylov-based sampling, demonstrating the applicability of IKQS to weighted Boolean satisfiability problems in addition to MaxCut and MIS.

\section{Conclusion}
\label{sec:conclusion}

In this work, we proposed IKQS, a non-variational quantum optimization framework based on Krylov subspace methods. 
IKQS addresses a fundamental limitation of conventional Krylov-based sampling for combinatorial optimization: classical candidate solutions are encoded as computational-basis states, yet their sampling probabilities remain unchanged under evolution generated by the diagonal cost Hamiltonian. 
To overcome this limitation, we introduced a problem-informed non-diagonal sampling Hamiltonian that enables Krylov dynamics to modify the sampling probabilities of candidate solutions.
By iteratively updating the reference state using high-quality sampled configurations, IKQS adaptively guides the sampling process toward promising regions of the solution space without requiring subspace diagonalization or variational parameter optimization.
We further established a theoretical bound on the probability of sampling near-optimal solutions under suitable conditions.

We evaluated IKQS on weighted MaxCut, weighted Max-$2$-SAT and weighted MIS problems, including experiments on IBM quantum processors with up to 154 qubits.
The results demonstrated competitive optimization performance across different problem sizes, with IKQS outperforming the evaluated QAOA baselines in most tested settings.
In particular, the use of problem-informed initial reference states improved sampling performance in several instances, while classical local search and feasibility recovery further enhanced solution quality. 
These findings demonstrate the effectiveness of combining Krylov-based quantum sampling with problem-informed reference state preparation and classical post-processing for constrained combinatorial optimization.

Future research directions include developing more effective reference-state preparation strategies and adaptive sampling Hamiltonians, incorporating error-suppression and error-mitigation techniques, and extending IKQS to more challenging combinatorial optimization problems. Advances in quantum hardware connectivity and gate fidelity could further enable efficient implementations on more complex graph structures. Building on the theoretical sampling bounds and classical benchmarks presented in this work, further investigations of computational resource scaling across larger and more diverse problem instances could provide deeper insights into the potential computational advantages of IKQS.

\begin{acknowledgements}
This work was supported by the Institute of Information \& Communications Technology Planning \& Evaluation (IITP) ITRC (Information Technology Research Center) funded by the Ministry of Science and ICT (MSIT), Korea (IITP-2026-RS-2026-25519864, $10\%$), by the IITP grant (No. 2019-0-00003, Research and Development of Core Technologies for Programming, Running, Implementing and Validating of Fault-Tolerant Quantum Computing System, $20\%$), by the National Research Foundation of Korea (RS-2025-02309510, $20\%$), by the Ministry of Trade, Industry, and Energy (MOTIE), Korea, under the Industrial Innovation Infrastructure Development Project (RS-2024-00466693, $20\%$), by Korean ARPA-H Project through the Korea Health Industry Development Institute (KHIDI), funded by the Ministry of Health \& Welfare, Korea (RS-2025-25456722, $20\%$), and by the InnoCORE program of the MSIT (Photonic artificial Intelligence COmputing REsearch Center, N10260101, $10\%$).
\end{acknowledgements}

\newpage
\clearpage

\onecolumngrid


\renewcommand{\thefigure}{S\arabic{figure}}
\renewcommand{\thetable}{S\arabic{table}}
\renewcommand{\theequation}{S\arabic{equation}}
\renewcommand{\thepage}{S\arabic{page}}
\renewcommand{\thesection}{\Roman{section}}

\setcounter{figure}{0}
\setcounter{table}{0}
\setcounter{section}{0}
\setcounter{equation}{0}
\setcounter{page}{1}

\begin{center}
{\bfseries\large
SUPPLEMENTARY INFORMATION FOR: KRYLOV-BASED QUANTUM SAMPLING FOR\\
COMBINATORIAL OPTIMIZATION
}
\end{center}

\vspace{0.5cm}


\section{GROUND-STATE AMPLITUDE OF THE SAMPLING HAMILTONIAN}
\label{supp1}

Let $\mathcal{H}$ be an $N$-dimensional Hilbert space with $N=2^n$, where $n$ is the number of qubits. 
Consider a weighted transverse-field Ising Hamiltonian
\begin{equation}
    H_\gamma=H_C-\gamma H_X,
    \qquad
    H_C=\sum_z C_z\ket{z}\bra{z},
    \qquad
    H_X=\sum_{i=1}^{n} \kappa_i X_i,
    \label{eq:weighted_tfim_hamiltonian}
\end{equation}
where $\gamma>0$, $\kappa_i\in\mathbb{R}$, and not all $\kappa_i$ are zero.
$H_\gamma$ is a Hermitian operator on $\mathcal{H}$ with eigenvalues ordered as $E_0\le E_1\le\cdots\le E_{N-1}$, and corresponding orthonormal eigenstates $\ket{\phi_0},\ket{\phi_1},\ldots,\ket{\phi_{N-1}}$.
Define $\Delta E_j:=E_j-E_0$, with $\Delta E_1>0$.

\setcounter{proposition}{0}
\begin{proposition}[Ground-state amplitude of a weighted transverse-field Ising Hamiltonian]
\label{proposition1}

Suppose that
\begin{equation}
    \ket{\phi_0}
    =
    \sum_{z\in\{0,1\}^n} a_z\ket{z}
    \label{eq:ground_state_expansion}
\end{equation}
is a ground state of $H_\gamma$ with ground-state energy $E_0$.
Then, for every $z\in\{0,1\}^n$,
\begin{equation}
    a_z
    =
    \frac{\gamma}{C_z-E_0}
    \sum_{i=1}^{n} \kappa_i a_{z\oplus e_i},
    \label{eq:ground_state_amplitude}
\end{equation}
where $z\oplus e_i$ denotes the bitstring obtained by flipping the $i$th bit of $z$.
\end{proposition}

\begin{proof}
The ground-state equation is
\begin{equation}
    (H_C-\gamma H_X)\ket{\phi_0}
    =
    E_0\ket{\phi_0}.
    \label{eq:ground_state_eigenvalue_equation}
\end{equation}
Projecting Eq.~\eqref{eq:ground_state_eigenvalue_equation} onto $\bra{z}$ and using $X_i\ket{z'}=\ket{z'\oplus e_i}$ gives
\begin{equation}
    (C_z-E_0)a_z
    =
    \gamma\sum_{i=1}^{n} \kappa_i a_{z\oplus e_i}.
    \label{eq:projected_ground_state_equation}
\end{equation}
By the Rayleigh--Ritz principle,
\begin{equation}
    E_0
    \le
    \bra{z}H_\gamma\ket{z}
    =
    C_z,
    \label{eq:rayleigh_ritz_basis_bound}
\end{equation}
since $\bra{z}H_X\ket{z}=0$.
Suppose, for contradiction, that $E_0=C_z$ for some $z$.
Because $H_\gamma-E_0 I\succeq0$ and $\bra{z}(H_\gamma-E_0 I)\ket{z}=0,$ we must have $(H_\gamma-E_0 I)\ket{z}=0$, and hence $\ket{z}$ would be a ground-state eigenvector. 
On the other hand,
\begin{equation}
    H_\gamma\ket{z}
    =
    C_z\ket{z}
    -
    \gamma
    \sum_{i=1}^{n}
    \kappa_i\ket{z\oplus e_i}.
    \label{eq:hamiltonian_on_basis_state}
\end{equation}
Since not all $\kappa_i$ are zero and the states
$\{\ket{z\oplus e_i}\}_{i=1}^{n}$ are mutually orthogonal,
\begin{equation}
    \left\|
        \sum_{i=1}^{n}
        \kappa_i\ket{z\oplus e_i}
    \right\|^2
    =
    \sum_{i=1}^{n}\kappa_i^2
    >
    0.
\end{equation}
Hence, the second term in
Eq.~\eqref{eq:hamiltonian_on_basis_state} is nonzero, so $\ket{z}$
cannot be an eigenvector, which gives a contradiction.
Thus, $C_z-E_0>0$, and dividing
Eq.~\eqref{eq:projected_ground_state_equation} by this quantity proves
Eq.~\eqref{eq:ground_state_amplitude}.
\end{proof}

For the sampling Hamiltonian considered in the main text, we choose
$\kappa_i\geq0$.
In this case, the off-diagonal matrix elements of $H_\gamma$ in the
computational basis are non-positive.
Let
\begin{equation}
    A=cI-H_\gamma,
\end{equation}
where $c$ is chosen sufficiently large such that $A$ is entrywise
non-negative.
Since the ground state of $H_\gamma$ corresponds to the eigenvector of
$A$ associated with its largest eigenvalue, the Perron--Frobenius
theorem implies that the ground-state amplitudes can be chosen
non-negative.
Therefore, for $\kappa_i\geq0$, each term
$\kappa_i a_{z\oplus e_i}$ in
Eq.~\eqref{eq:ground_state_amplitude} is non-negative, and the
neighboring contributions add constructively rather than canceling each
other.

\begin{figure}[t]
    \centering
    \includegraphics[width=\textwidth]{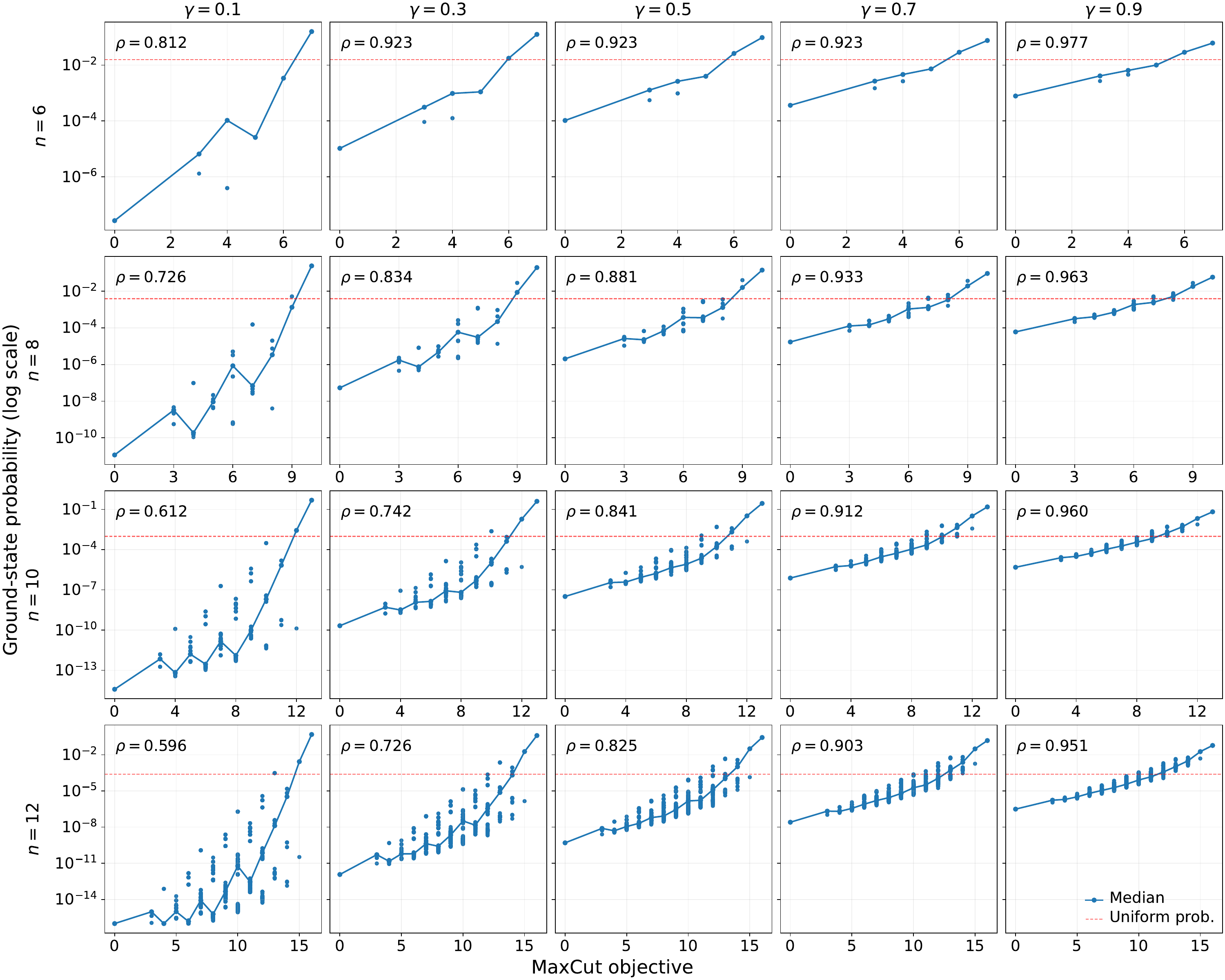}
    \caption{
    Log-scaled ground-state probabilities of computational-basis configurations for $3$-regular weighted MaxCut instances with $n=6,8,10,$ and $12$ (rows) and $\gamma=0.1,0.3,0.5,0.7,$ and $0.9$ (columns).
    The edge weights are independently sampled from $\mathrm{Unif}(0,1)$ using random seed 42, and $\kappa_i$ is set to the weighted degree of vertex $i$.
    Each marker represents an individual configuration, with the log-scaled ground-state probability as a function of its MaxCut objective value.
    The solid line indicates the median probability at each objective value, while the red dashed line denotes the uniform probability $2^{-n}$.
    The Spearman correlation coefficient $\rho$ is reported in each panel.
    Across the considered system sizes and values of $\gamma$, the ground-state probabilities generally exhibit a positive correlation with the objective value, while the spread among configurations with the same objective value reflects the dependence on neighboring configurations described by Proposition~\ref{prop:ground_state_amplitude}.
    }
    \label{fig:Spearman}
\end{figure}

\begin{figure}[t]
    \centering
    \includegraphics[width=\textwidth]{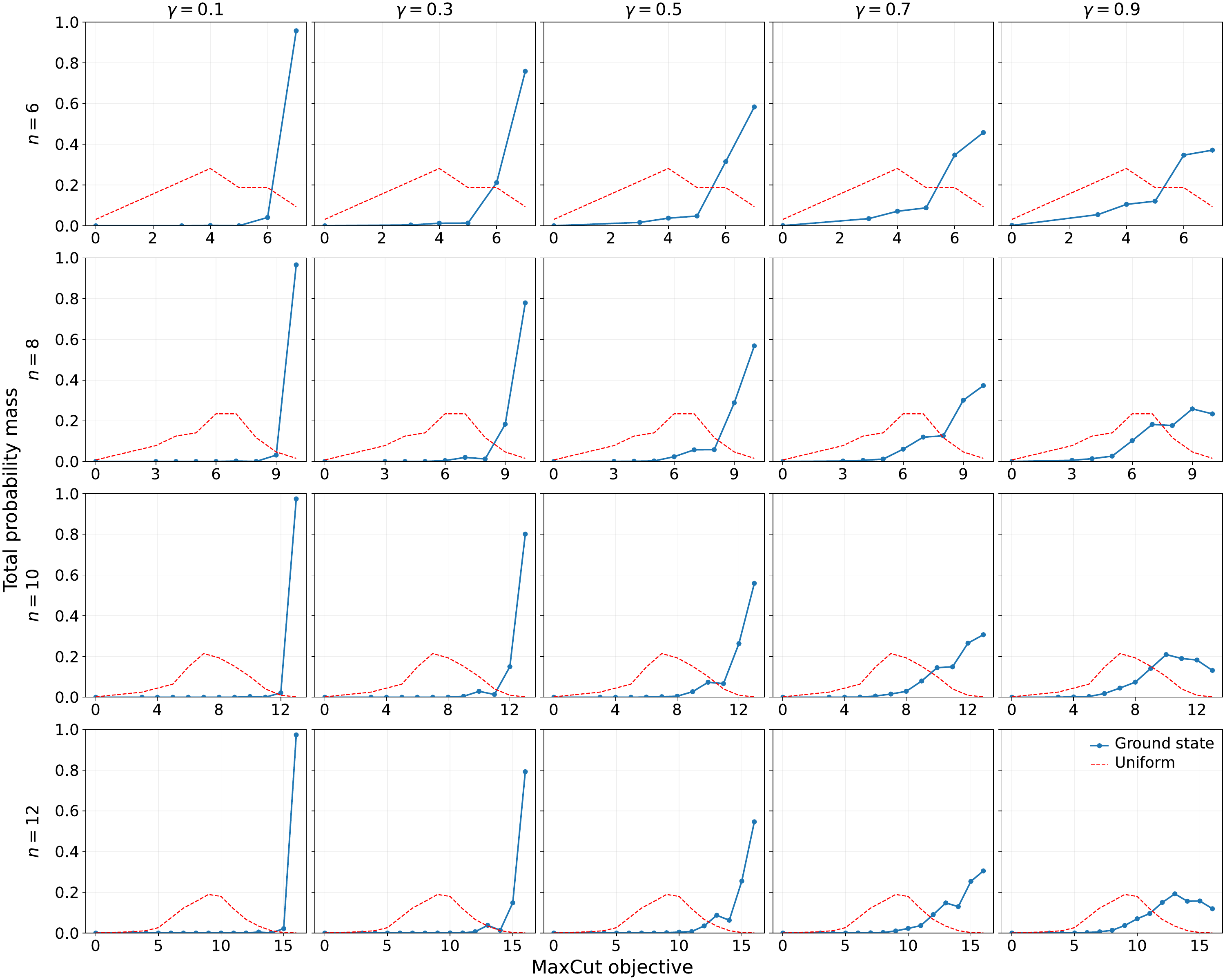}
    \caption{
    Total probability mass of the ground state aggregated by MaxCut objective value for $3$-regular weighted MaxCut instances with $n=6,8,10,$ and $12$ (rows) and $\gamma=0.1,0.3,0.5,0.7,$ and $0.9$ (columns).
    The edge weights are independently sampled from $\mathrm{Unif}(0,1)$ using random seed 42, and $\kappa_i$ is set to the weighted degree of vertex $i$.
    The solid line shows the probability mass induced by the ground state of $H_\gamma$, while the red dashed line shows the corresponding probability mass under uniform sampling.
    Across the considered parameter range, the ground-state distribution shifts probability mass toward configurations with larger objective values relative to uniform sampling, with the degree of concentration depending on $\gamma$.
    }
    \label{fig:prob_obj}
\end{figure}

\clearpage
\section{HIGH-QUALITY SAMPLING GUARANTEE OF KRYLOV-BASED QUANTUM SAMPLING}
\label{supp2}

\subsection{Rayleigh--Ritz error of Krylov subspace approximation}

The goal of Krylov Quantum Diagonalization is to estimate $E_{0}$, the ground state energy of $H_{\gamma}.$
Given some reference state $\ket{\psi_{0}},$ consider the Krylov subspace $\mathcal{S}$ spanned by the Krylov states
\begin{equation}
\ket{\psi_k}=e^{-ikH_{\gamma}\Delta t}\ket{\psi_0},
\qquad
k\in\{0,1,\ldots,K-1\},
\label{eq:krylov_states}
\end{equation}
for some time step $\Delta t$ and dimension $K$.
Solving the generalized eigenvalue problem
\begin{equation*}
    \tilde{H}v=\tilde{E}\tilde{S}v,
    \qquad
    \tilde{H}_{jk}:=\braket{\psi_{j}|H_{\gamma}|\psi_{k}}, 
    \qquad
    \tilde{S}_{jk}:=\braket{\psi_{j}|\psi_{k}}, 
\end{equation*}
gives the approximate minimum eigenvalue $\tilde{E}_{0}$ and corresponding Ritz state 
$\ket{\phi}=\sum_{k=0}^{K-1}v_{k}\ket{\psi_{k}}\in\mathcal{S}.$

Let 
\begin{equation}
\ket{\psi_0}=\sum_{j=0}^{N-1}c_j\ket{\phi_j},
\qquad
c_0\neq0.
\label{eq:reference_state_eigenbasis_expansion}
\end{equation}
be the eigenstate decomposition of the reference state.
The value $|c_{0}|^{2}=|\braket{\phi_{0}|\psi_{0}}|^{2}$ is the overlap of the initial state $\ket{\psi_{0}}$ with the ground state $\ket{\phi_{0}}.$

Following the polynomial construction used in the proof of the Krylov
energy-error bound in Ref.~\cite{yu2025skqd}, there exists an
unnormalized state
\begin{equation}
\ket{\tilde{\phi}_K}
=
\sum_{k=0}^{K-1}u_k\ket{\psi_k},
\qquad
\sum_{k=0}^{K-1}|u_k|^2\le1,
\qquad
\|\tilde{\phi}_K\|\ge |c_0|.
\label{eq:auxiliary_krylov_state}
\end{equation}
Define its normalized version by
\begin{equation}
\ket{\widehat{\phi}_K}
:=
\frac{\ket{\tilde{\phi}_K}}{\|\tilde{\phi}_K\|}
=
\sum_{k=0}^{K-1}d_k\ket{\psi_k},
\qquad
d_k
:=
\frac{u_k}{\|\tilde{\phi}_K\|}.
\label{eq:normalized_auxiliary_krylov_state}
\end{equation}
The coefficients therefore satisfy
\begin{equation}
\sum_{k=0}^{K-1}|d_k|^2
=
\frac{\sum_{k=0}^{K-1}|u_k|^2}
{\|\tilde{\phi}_K\|^2}
\le
\frac{1}{|c_0|^2}.
\label{eq:auxiliary_coefficient_norm_bound}
\end{equation}

The following result follows from the construction used in the proof of
Theorem 2 of Ref.~\cite{yu2025skqd}.

\setcounter{theorem}{1}
\begin{theorem}[Rayleigh--Ritz error of Krylov subspace approximation]
\label{theorem2}
Let $\Delta t=\frac{\pi}{\Delta E_{N-1}}.$ 
Assume that $K$ is odd; for even $K$ we can use the bound for $K-1$.
Then $\ket{\tilde{\phi}_K}$ satisfies
\begin{equation}
0
\le
\tilde{E}_{0}-E_{0}
\le
\frac{
\bra{\tilde{\phi}_K}
(H_\gamma-E_0)
\ket{\tilde{\phi}_K}
}{
\braket{\tilde{\phi}_K|\tilde{\phi}_K}
}
\le
\varepsilon_K,
\label{eq:krylov_energy_error_bound}
\end{equation}
where
\begin{equation}
\varepsilon_K
:=
8\Delta E_{N-1}
\left(
\frac{1-|c_0|^2}{|c_0|^2}
\right)
\left(
1+
\frac{\pi\Delta E_1}{\Delta E_{N-1}}
\right)^{-(K-1)}.
\label{eq:krylov_error_epsilon}
\end{equation}
\end{theorem}
Since the Rayleigh quotient is invariant under normalization, the Rayleigh-quotient bound in Eq.~\eqref{eq:krylov_energy_error_bound} can equivalently be written as
\begin{equation}
0
\le
\bra{\widehat{\phi}_K}H_\gamma\ket{\widehat{\phi}_K}
-
E_0
\le
\varepsilon_K.
\label{eq:normalized_krylov_energy_error}
\end{equation}

\subsection{Proofs and details for Theorem 1}

\begin{definition}[$\delta$-optimality]
\label{definition1}
Define the minimum classical cost as $C_*:=\min_z C_z.$
For a quality tolerance $\delta>0$, the set of
$\delta$-optimal configurations and the corresponding projector are defined by
\begin{equation}
\mathcal{Q}_\delta:=\{z:C_z\le C_*+\delta\},
\qquad
\Pi_\delta:=\sum_{z\in\mathcal{Q}_\delta}\ket{z}\bra{z}.
\label{eq:delta_optimal_set_projector}
\end{equation}
\end{definition}

\setcounter{theorem}{0}
\begin{theorem}[High-quality sampling guarantee of Krylov-based Quantum Sampling]
\label{theorem1}
For an odd positive integer $K$, suppose all $KM$ computational-basis measurements are mutually independent, with $M$ measurements performed
on each of the $K$ Krylov states
$\ket{\psi_0},\ldots,\ket{\psi_{K-1}}$, and assume
\begin{equation}
\varepsilon_K<\Delta E_1.
\label{eq:krylov_error_gap_condition}
\end{equation}
Then the probability of sampling at least one $\delta$-optimal
bitstring, i.e., at least one sample in $\mathcal{Q}_\delta$, satisfies
\begin{equation}
P_{\mathrm{succ}}
\ge
1-
\exp\!\left(
-M|c_0|^2\beta_{\delta,K}
\right).
\label{eq:success_probability_bound}
\end{equation}
Here $\beta_{\delta,K}$ is defined in
Eq.~\eqref{eq:beta_delta_k_definition}. Consequently, if
$\beta_{\delta,K}>0$, then for any $0<\eta<1$,
\begin{equation}
M
\ge
\frac{\log(1/\eta)}{|c_0|^2\beta_{\delta,K}}
\label{eq:sample_complexity_bound}
\end{equation}
samples per Krylov state are sufficient to obtain at least one
$\delta$-optimal bitstring with probability at least $1-\eta$.
\end{theorem}

We prove Theorem \ref{theorem1} using the following Lemmas.
The following is the non-strict variant of Lemma 1 of
Ref.~\cite{yu2025skqd}.

\begin{lemma}[A low-energy state is close to the ground state]
\label{lemma1}
Let $H$ be a Hamiltonian with normalized ground state $\ket{\phi_0}$
and spectral gap $\Delta E_1>0$. Suppose a normalized state
$\ket{\psi}$ satisfies
\begin{equation}
\braket{\psi|H|\psi}
-
\braket{\phi_{0}|H|\phi_{0}}
\le
\varepsilon,
\qquad
0\le\varepsilon\le\Delta E_1.
\label{eq:low_energy_condition}
\end{equation}
After choosing the global phase of $\ket{\psi}$ so that
$\braket{\phi_0|\psi}\ge0$,
\begin{equation}
\|\psi-\phi_0\|^2
\le
\tau_{K}
:=
2\left(
1-
\sqrt{1-\frac{\varepsilon}{\Delta E_1}}
\right).
\label{eq:energy_to_distance_bound}
\end{equation}
\end{lemma}

Combining Eqs.~\eqref{eq:normalized_krylov_energy_error} and
\eqref{eq:energy_to_distance_bound} gives
\begin{equation}
\|\widehat{\phi}_K-\phi_0\|^2
\le
\tau_K.
\label{eq:auxiliary_state_distance_bound}
\end{equation}

For convenience, denote the operator norm of the mixing Hamiltonian by
\begin{equation}
\Lambda_X:=\|H_X\|.
\label{eq:mixing_hamiltonian_norm}
\end{equation}

\begin{lemma}[Ground-state concentration on high-quality configurations]
\label{lemma2}
The ground state $\ket{\phi_0}$ of $H_\gamma$ satisfies
\begin{equation}
\bra{\phi_0}\Pi_\delta\ket{\phi_0}
\ge
\beta_\delta^{(0)}
:=
\left[
1-\left(\frac{\gamma\Lambda_X}{\delta}\right)^2
\right]_+.
\label{eq:ground_state_quality_concentration}
\end{equation}
\end{lemma}

\begin{proof}
Let
\begin{equation}
\overline{\Pi}_\delta:=I-\Pi_\delta.
\label{eq:complement_quality_projector}
\end{equation}
The ground-state equation can be written as
\begin{equation}
(H_C-E_0)\ket{\phi_0}
=
\gamma H_X\ket{\phi_0}.
\label{eq:shifted_ground_state_equation}
\end{equation}
For any classical optimum $z_*$, the Rayleigh--Ritz principle gives
\begin{equation}
E_0
\le
\bra{z_*}H_\gamma\ket{z_*}
=
C_*.
\label{eq:ground_energy_classical_bound}
\end{equation}
If $z\notin\mathcal{Q}_\delta$, then
$C_z>C_*+\delta$, and hence
$C_z-E_0\ge\delta$. Therefore,
\begin{equation}
\overline{\Pi}_\delta
(H_C-E_0)
\overline{\Pi}_\delta
\ge
\delta\,\overline{\Pi}_\delta.
\label{eq:complement_subspace_gap}
\end{equation}
Applying $\overline{\Pi}_\delta$ to
Eq.~\eqref{eq:shifted_ground_state_equation} yields
\begin{align}
\delta\,
\|\overline{\Pi}_\delta\ket{\phi_0}\|
&\le
\|\overline{\Pi}_\delta(H_C-E_0)\ket{\phi_0}\|
\nonumber\\
&=
\gamma\|\overline{\Pi}_\delta H_X\ket{\phi_0}\|
\nonumber\\
&\le
\gamma\|H_X\|
=
\gamma\Lambda_X.
\label{eq:complement_norm_bound_linear}
\end{align}
Thus
\begin{equation}
\|\overline{\Pi}_\delta\ket{\phi_0}\|^2
\le
\left(\frac{\gamma\Lambda_X}{\delta}\right)^2.
\label{eq:bad_weight_bound}
\end{equation}
Using
$\bra{\phi_0}\Pi_\delta\ket{\phi_0}
=1-\|\overline{\Pi}_\delta\ket{\phi_0}\|^2$
and the nonnegativity of the left-hand side proves
Eq.~\eqref{eq:ground_state_quality_concentration}.
\end{proof}

\begin{lemma}[Stability of high-quality weight]
\label{lemma3}
Suppose a normalized state $\ket{\psi}$ satisfies
\begin{equation}
\|\psi-\phi_0\|^2\le\tau_K.
\label{eq:state_distance_assumption}
\end{equation}
Then
\begin{equation}
\bra{\psi}\Pi_\delta\ket{\psi}
\ge
\beta_{\delta,K}
:=
\left[
\sqrt{\beta_\delta^{(0)}}
-
\sqrt{\tau_K}
\right]_+^2.
\label{eq:beta_delta_k_definition}
\end{equation}
\end{lemma}

\begin{proof}
By the triangle inequality and the contractivity of an orthogonal
projector,
\begin{align}
\|\Pi_\delta\ket{\psi}\|
&\ge
\|\Pi_\delta\ket{\phi_0}\|
-
\|\Pi_\delta(\ket{\psi}-\ket{\phi_0})\|
\nonumber\\
&\ge
\sqrt{\beta_\delta^{(0)}}
-
\|\psi-\phi_0\|
\nonumber\\
&\ge
\sqrt{\beta_\delta^{(0)}}
-
\sqrt{\tau_K}.
\label{eq:projected_state_triangle_bound}
\end{align}
Since $\|\Pi_\delta\ket{\psi}\|\ge0$, the right-hand side can be
replaced by its positive part. Squaring then proves
Eq.~\eqref{eq:beta_delta_k_definition}.
\end{proof}

\begin{lemma}[Aggregate visibility across Krylov states]
\label{lemma4}
For each Krylov state, define
\begin{equation}
g_k
:=
\bra{\psi_k}\Pi_\delta\ket{\psi_k}
=
\Pr_{z\sim|\psi_k|^2}
\!\left[z\in\mathcal{Q}_\delta\right].
\label{eq:krylov_quality_probability}
\end{equation}
If
\begin{equation}
\bra{\widehat{\phi}_K}\Pi_\delta\ket{\widehat{\phi}_K}
\ge
\beta_{\delta,K},
\label{eq:auxiliary_quality_bound}
\end{equation}
then
\begin{equation}
\sum_{k=0}^{K-1}g_k
\ge
|c_0|^2\beta_{\delta,K}.
\label{eq:aggregate_visibility_bound}
\end{equation}
\end{lemma}

\begin{proof}
Using Eq.~\eqref{eq:normalized_auxiliary_krylov_state}, the triangle
inequality, and then Cauchy--Schwarz,
\begin{align}
\sqrt{\beta_{\delta,K}}
&\le
\|\Pi_\delta\ket{\widehat{\phi}_K}\|
\nonumber\\
&\le
\sum_{k=0}^{K-1}|d_k|\,\|\Pi_\delta\ket{\psi_k}\|
\nonumber\\
&=
\sum_{k=0}^{K-1}|d_k|\sqrt{g_k}
\nonumber\\
&\le
\left(\sum_{k=0}^{K-1}|d_k|^2\right)^{1/2}
\left(\sum_{k=0}^{K-1}g_k\right)^{1/2}
\nonumber\\
&\le
\frac{1}{|c_0|}
\left(\sum_{k=0}^{K-1}g_k\right)^{1/2},
\label{eq:cauchy_visibility_bound}
\end{align}
where the last inequality uses
Eq.~\eqref{eq:auxiliary_coefficient_norm_bound}. Squaring both sides gives
Eq.~\eqref{eq:aggregate_visibility_bound}.
\end{proof}

\subsubsection{Proof of Theorem \ref{theorem1}}

\begin{proof}
Under Eq.~\eqref{eq:krylov_error_gap_condition},
Eq.~\eqref{eq:auxiliary_state_distance_bound} and Lemma~\ref{lemma3} imply
\begin{equation}
\bra{\widehat{\phi}_K}\Pi_\delta\ket{\widehat{\phi}_K}
\ge
\beta_{\delta,K}.
\label{eq:auxiliary_quality_bound_theorem}
\end{equation}
Lemma~\ref{lemma4} therefore gives
\begin{equation}
\sum_{k=0}^{K-1}g_k
\ge
|c_0|^2\beta_{\delta,K}.
\label{eq:aggregate_visibility_theorem}
\end{equation}

For a fixed $k$, the probability that none of the $M$ independent
measurements of $\ket{\psi_k}$ yields a bitstring in
$\mathcal{Q}_\delta$ is $(1-g_k)^M$. Independence across all
measurements then gives
\begin{align}
P_{\mathrm{fail}}
&=
\prod_{k=0}^{K-1}(1-g_k)^M
\nonumber\\
&\le
\prod_{k=0}^{K-1}e^{-Mg_k}
\nonumber\\
&=
\exp\!\left(-M\sum_{k=0}^{K-1}g_k\right)
\nonumber\\
&\le
\exp\!\left(-M|c_0|^2\beta_{\delta,K}\right).
\label{eq:failure_probability_bound}
\end{align}
Since $P_{\mathrm{succ}}=1-P_{\mathrm{fail}}$, this proves
Eq.~\eqref{eq:success_probability_bound}. Finally,
$P_{\mathrm{fail}}\le\eta$ is guaranteed whenever
Eq.~\eqref{eq:sample_complexity_bound} holds.
\end{proof}

\clearpage
\section{Details and results of simulated annealing}
\label{supp3}

Simulated annealing (SA) is a stochastic optimization algorithm inspired by the thermal annealing process in statistical physics. 
It explores the solution space through a sequence of local updates while gradually decreasing a temperature parameter \(T\), which controls the probability of accepting unfavorable moves.
Given the current solution $b$ and a candidate solution $b'$, the change in the maximization objective is defined as $\Delta f=f(b')-f(b)$.
The candidate solution is accepted according to the Metropolis criterion,
\begin{equation}
    P_{\mathrm{acc}} = \min\left(1, \exp\left(\frac{\Delta f}{T}\right)\right).
\end{equation}
This acceptance rule allows SA to accept not only improving moves but also moves that decrease the objective value, thereby helping the algorithm escape local optima. 
At high temperatures, unfavorable moves are accepted relatively frequently, promoting exploration of the solution space. 
As the temperature decreases, such moves become less likely, and the algorithm increasingly favors improving moves.

\begin{figure}[H]
    \centering
    \subfloat[MaxCut]{
        \includegraphics[width=0.49\columnwidth]
        {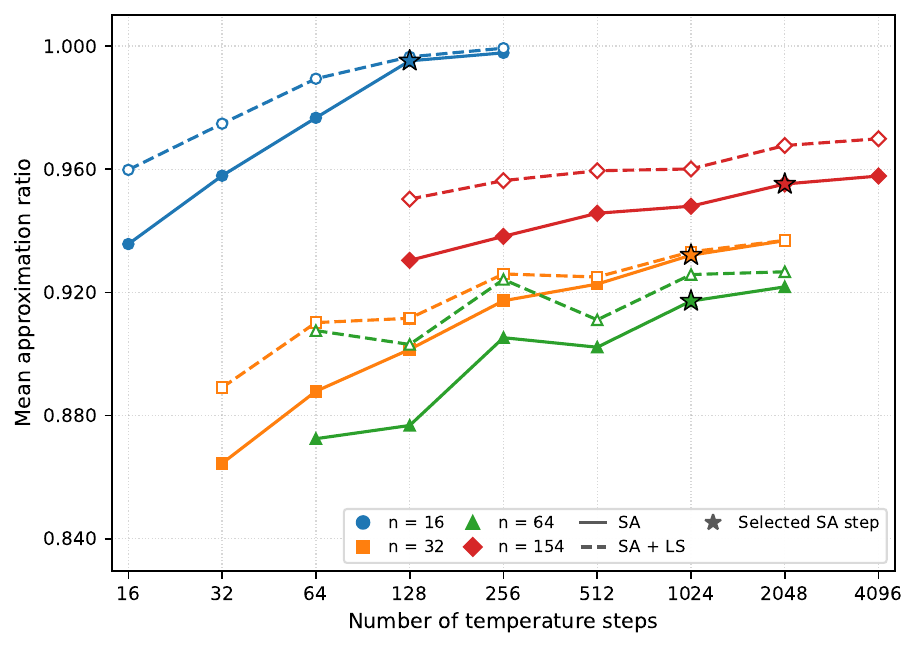}
        \label{fig:sa_maxcut_convergence}
    }
    \hfill
    \subfloat[MIS]{
        \includegraphics[width=0.49\columnwidth]
        {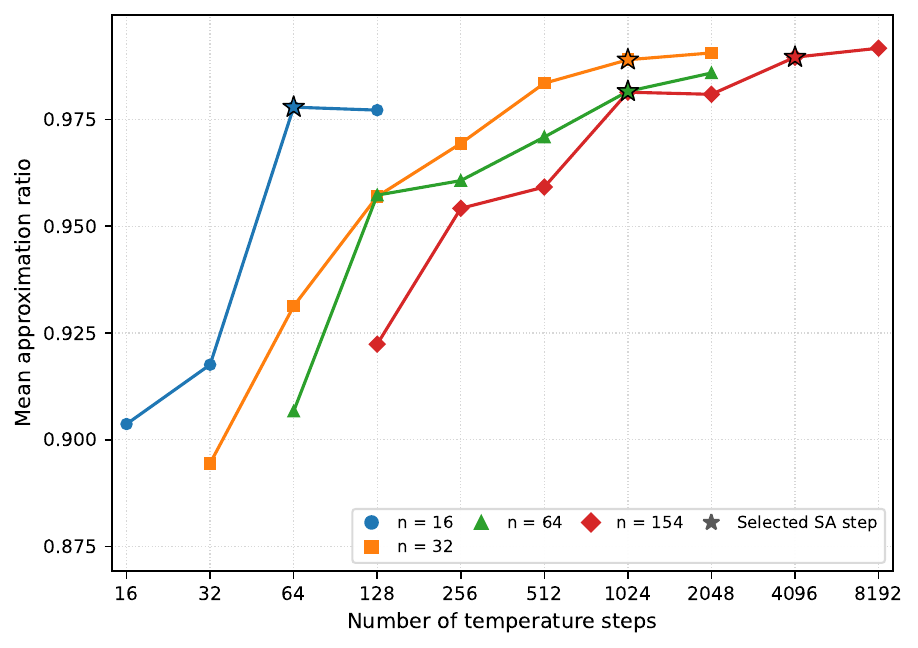}
        \label{fig:sa_mis_convergence}
    }
    \hfill
    \subfloat[Max-$2$-SAT]{
        \includegraphics[width=0.49\columnwidth]
        {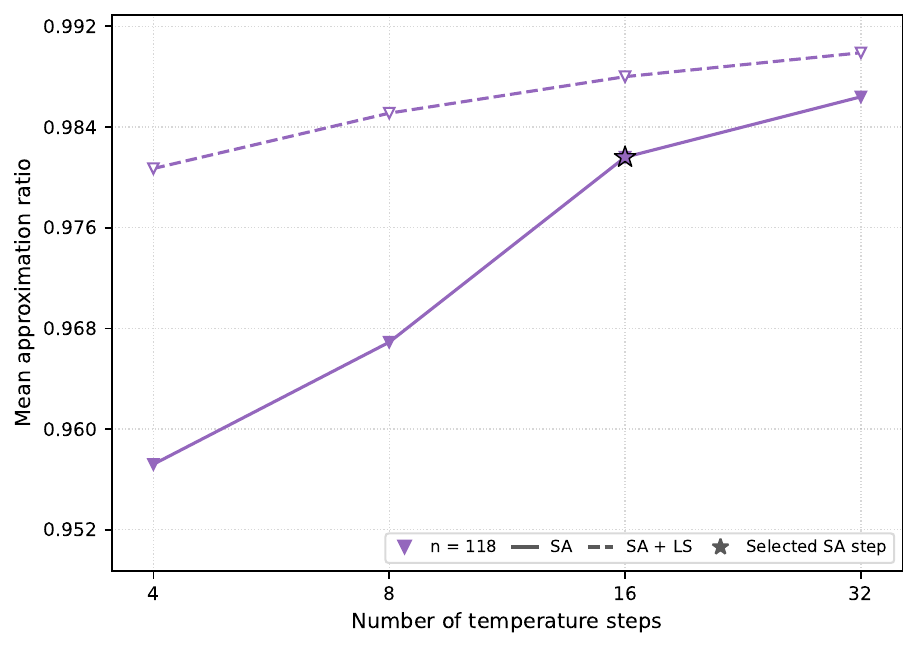}
        \label{fig:sa_max2sat_convergence}
    }
    \caption{
    Convergence of simulated annealing for (a) weighted MaxCut, (b) weighted MIS, and (c) Max-$2$-SAT instances.
    The mean approximation ratio is plotted as a function of the number of temperature steps, with the number of proposals per temperature fixed to the problem size $n$.
    Different colors represent different problem sizes.
    Stars indicate the selected annealing schedules used for comparison with other methods.
    For MaxCut and Max-$2$-SAT, dashed lines represent the results with local-search post-processing.
    }
    \label{fig:sa_convergence}
\end{figure}

In our experiments, we set the number of proposed updates at each temperature to the number of binary variables $n$. 
To assess the performance convergence of SA, we examine the dependence of the mean approximation ratio on the number of temperature steps.
Let $r(T_{i})$ denote the mean approximation ratio obtained using $T_{i}$ temperature steps, averaged over the problem instances.
We select the smallest tested number of temperature steps for which the maximum subsequent improvement in the mean approximation ratio is less than $0.005$:
\begin{equation}
    i^* = \min\{
    i : \max_{j>i}\left[r(T_j)-r(T_i)\right]<0.005
    \}.
    \label{eq:sa_convergence}
\end{equation}
The approximation ratio obtained at the selected number of temperature steps is used as the SA baseline for comparison with other methods. 
Tables~\ref{tab:sa_maxcut_convergence}, \ref{tab:sa_mis_convergence}, and \ref{tab:sa_max2sat_convergence} summarize the approximation ratios obtained with different numbers of temperature steps for MaxCut, MIS, and Max-$2$-SAT, respectively.
The selected schedules are highlighted in bold in the following tables.
Figure~\ref{fig:sa_convergence} illustrates the convergence behavior of the mean approximation ratio as the number of temperature steps increases for each problem.

\begin{table}[H]
\centering
\caption{
Approximation ratios of simulated annealing for weighted MaxCut instances with different numbers of temperature steps.
The number of proposals per temperature is fixed to $n$.
Results are reported as mean $\pm$ standard deviation over 30 instances for $n=16,32$ and 10 instances for $n=64,154$. 
The selected annealing schedules are highlighted in bold.
}
\label{tab:sa_maxcut_convergence}
\footnotesize
\setlength{\tabcolsep}{4pt}
\renewcommand{\arraystretch}{1.1}
\resizebox{\textwidth}{!}{%
\begin{tabular}{lcccccccc}
\toprule
 & \multicolumn{2}{c}{$n=16$}
 & \multicolumn{2}{c}{$n=32$}
 & \multicolumn{2}{c}{$n=64$}
 & \multicolumn{2}{c}{$n=154$} \\
\cmidrule(lr){2-3}
\cmidrule(lr){4-5}
\cmidrule(lr){6-7}
\cmidrule(lr){8-9}
Temp. steps
 & w/o Local Search & w/ Local Search
 & w/o Local Search & w/ Local Search
 & w/o Local Search & w/ Local Search
 & w/o Local Search & w/ Local Search \\
\midrule
16
 & $0.9357\pm0.0502$ & $0.9598\pm0.0374$
 & -- & --
 & -- & --
 & -- & -- \\
32
 & $0.9579\pm0.0400$ & $0.9748\pm0.0345$
 & $0.8645\pm0.0331$ & $0.8891\pm0.0348$
 & -- & --
 & -- & -- \\
64
 & $0.9767\pm0.0283$ & $0.9894\pm0.0213$
 & $0.8879\pm0.0296$ & $0.9102\pm0.0252$
 & $0.8725\pm0.0301$ & $0.9076\pm0.0248$
 & -- & -- \\
128
 & $\mathbf{0.9952\pm0.0112}$ & $\mathbf{0.9965\pm0.0105}$
 & $0.9015\pm0.0246$ & $0.9116\pm0.0233$
 & $0.8768\pm0.0214$ & $0.9031\pm0.0133$
 & $0.9304\pm0.0114$ & $0.9503\pm0.0081$ \\
256
 & $0.9978\pm0.0058$ & $0.9993\pm0.0028$
 & $0.9173\pm0.0246$ & $0.9260\pm0.0210$
 & $0.9053\pm0.0166$ & $0.9242\pm0.0143$
 & $0.9382\pm0.0126$ & $0.9563\pm0.0114$ \\
512
 & -- & --
 & $0.9227\pm0.0239$ & $0.9250\pm0.0236$
 & $0.9022\pm0.0184$ & $0.9111\pm0.0214$
 & $0.9457\pm0.0153$ & $0.9595\pm0.0104$ \\
1024
 & -- & --
 & $\mathbf{0.9321\pm0.0185}$ & $\mathbf{0.9332\pm0.0177}$
 & $\mathbf{0.9172\pm0.0156}$ & $\mathbf{0.9258\pm0.0139}$
 & $0.9480\pm0.0086$ & $0.9601\pm0.0075$ \\
2048
 & -- & --
 & $0.9368\pm0.0183$ & $0.9369\pm0.0182$
 & $0.9218\pm0.0142$ & $0.9267\pm0.0144$
 & $\mathbf{0.9552\pm0.0074}$ & $\mathbf{0.9677\pm0.0059}$ \\
4096
 & -- & --
 & -- & --
 & -- & --
 & $0.9578\pm0.0054$ & $0.9699\pm0.0057$ \\
\bottomrule
\end{tabular}%
}
\end{table}

\begin{table}[H]
\centering
\caption{
Approximation ratios of simulated annealing for weighted MIS instances with different numbers of temperature steps.
The number of proposals per temperature is fixed to $n$.
Results are reported as mean $\pm$ standard deviation over 30 instances for $n=16,32$ and 10 instances for $n=64,154$.
The selected annealing schedules are highlighted in bold.
}
\label{tab:sa_mis_convergence}
\footnotesize
\setlength{\tabcolsep}{8pt}
\renewcommand{\arraystretch}{1.1}
\begin{tabular}{lcccc}
\toprule
Temp. steps
 & $n=16$
 & $n=32$
 & $n=64$
 & $n=154$ \\
\midrule
16
 & $0.9037\pm0.0921$
 & --
 & --
 & -- \\
32
 & $0.9176\pm0.0730$
 & $0.8945\pm0.0698$
 & --
 & -- \\
64
 & $\mathbf{0.9779\pm0.0357}$
 & $0.9313\pm0.0543$
 & $0.9067\pm0.0374$
 & -- \\
128
 & $0.9772\pm0.0404$
 & $0.9570\pm0.0389$
 & $0.9573\pm0.0305$
 & $0.9224\pm0.0201$ \\
256
 & --
 & $0.9694\pm0.0334$
 & $0.9607\pm0.0230$
 & $0.9542\pm0.0147$ \\
512
 & --
 & $0.9835\pm0.0269$
 & $0.9709\pm0.0225$
 & $0.9592\pm0.0166$ \\
1024
 & --
 & $\mathbf{0.9890\pm0.0241}$
 & $\mathbf{0.9816\pm0.0124}$
 & $0.9814\pm0.0119$ \\
2048
 & --
 & $0.9906\pm0.0237$
 & $0.9859\pm0.0137$
 & $0.9809\pm0.0123$ \\
4096
 & --
 & --
 & --
 & $\mathbf{0.9896\pm0.0074}$ \\
8192
 & --
 & --
 & --
 & $0.9917\pm0.0057$ \\
\bottomrule
\end{tabular}
\end{table}

\begin{table}[H]
\centering
\caption{
Approximation ratios of simulated annealing for weighted Max-$2$-SAT instances with different numbers of temperature steps.
The number of proposals per temperature is fixed to $n$.
Results are reported as mean $\pm$ standard deviation over 10 instances for $n=118$.
The selected annealing schedules are highlighted in bold.
}
\label{tab:sa_max2sat_convergence}
\footnotesize
\setlength{\tabcolsep}{12pt}
\renewcommand{\arraystretch}{1.1}
\begin{tabular}{lcc}
\toprule
 & \multicolumn{2}{c}{$n=118$} \\
\cmidrule(lr){2-3}
Temp. steps
 & w/o Local Search & w/ Local Search \\
\midrule
4
 & $0.9572\pm0.0117$ & $0.9807\pm0.0082$ \\
8
 & $0.9669\pm0.0094$ & $0.9851\pm0.0060$ \\
16
 & $\mathbf{0.9816\pm0.0066}$ & $\mathbf{0.9880\pm0.0068}$ \\
32
 & $0.9864\pm0.0057$ & $0.9899\pm0.0065$ \\
\bottomrule
\end{tabular}
\end{table}

\clearpage
\section{Details of IQP circuit optimization}
\label{supp4}

To construct a problem-informed initial reference state for IKQS, we employ a parameterized instantaneous quantum polynomial-time (IQP) circuit optimized using \texttt{IQPopt}~\cite{armengol2026iqpopt}.
For a binary optimization problem with $n$ variables, let $V=\{1,\ldots,n\}$ denote the set of variable indices and $E$ denote the set of interacting variable pairs.
We construct the IQP circuit using single-qubit Pauli-$X$ rotations for individual variables and two-qubit Pauli-$XX$ rotations for interacting variable pairs.
The resulting parameterized state is given by
\begin{equation}
    |\psi_{\mathrm{IQP}}(\boldsymbol{\theta})\rangle
    =
    U_{\mathrm{IQP}}(\boldsymbol{\theta})
    |0\rangle^{\otimes n},
\end{equation}
where
\begin{equation}
    U_{\mathrm{IQP}}(\boldsymbol{\theta})
    =
    \prod_{i\in V}e^{i\theta_i X_i}
    \prod_{(i,j)\in E}e^{i\theta_{ij}X_iX_j},
\end{equation}
and $\boldsymbol{\theta}$ denotes the $n+|E|$ trainable parameters.
Since all generators are products of Pauli-$X$ operators and mutually commute, the circuit belongs to the IQP family.

The circuit parameters are optimized by minimizing the expectation value of the corresponding cost Hamiltonian,
\begin{equation}
    \mathcal{L}_{\mathrm{IQP}}(\boldsymbol{\theta})
    =
    \langle\psi_{\mathrm{IQP}}(\boldsymbol{\theta})|
    H_C
    |\psi_{\mathrm{IQP}}(\boldsymbol{\theta})\rangle.
\end{equation}
For the weighted MaxCut, MIS, and Max-$2$-SAT problems considered in this work, the cost Hamiltonian can be expressed, up to an additive constant, as
\begin{equation}
    H_C
    =
    \sum_{i\in V}h_i Z_i
    +
    \sum_{(i,j)\in E}J_{ij}Z_iZ_j,
\end{equation}
where $h_i$ and $J_{ij}$ are problem-dependent coefficients.
The loss function can therefore be evaluated as
\begin{equation}
    \mathcal{L}_{\mathrm{IQP}}(\boldsymbol{\theta})
    =
    \sum_{i\in V}
    h_i\langle Z_i\rangle_{\boldsymbol{\theta}}
    +
    \sum_{(i,j)\in E}
    J_{ij}\langle Z_iZ_j\rangle_{\boldsymbol{\theta}},
\end{equation}
where
\begin{equation}
    \langle P\rangle_{\boldsymbol{\theta}}
    =
    \langle\psi_{\mathrm{IQP}}(\boldsymbol{\theta})|
    P
    |\psi_{\mathrm{IQP}}(\boldsymbol{\theta})\rangle.
\end{equation}
Minimizing this loss function favors IQP states with lower expected classical cost.

A key advantage of \texttt{IQPopt} is that the required Pauli-$Z$ expectation values can be estimated using a classical Monte Carlo method without explicitly simulating the full quantum state.
This enables the IQP circuit parameters to be optimized entirely on classical hardware, eliminating the need for quantum measurements during training.

In our experiments, we optimize the IQP circuit parameters using the Adam optimizer with a learning rate of $10^{-3}$ for $1000$ iterations.
The parameters are initialized independently from $\mathcal{N}(0,1)$, and $100$ Monte Carlo samples are used to estimate the expectation values during optimization.
After optimization, the resulting parameters $\boldsymbol{\theta}^{*}$ are used to construct the IQP circuit with single-qubit $R_X(-2\theta_i^{*})$ and two-qubit $R_{XX}(-2\theta_{ij}^{*})$ gates.
The optimized state $|\psi_{\mathrm{IQP}}(\boldsymbol{\theta}^{*})\rangle$ is then used as the initial reference state for IKQS, providing a problem-informed starting distribution for subsequent Krylov evolution.


%

\end{document}